# Testing Circulation-Based Emergent Constraints on Projections of Northern Hemisphere Tropical Cyclone Activity

Megha Rao[a], Gan Zhang[a], Kevin A. Reed[b], Isla R. Simpson[c], Brian Medeiros[c], Kevin I. Hodges[d], Dan Fu[e]

[a] *Department of Climate, Meteorology, and Atmospheric Sciences, University of Illinois at Urbana-Champaign, Urbana-Champaign, Illinois*

[b] *School of Marine and Atmospheric Sciences, Stony Brook University, State University of New York, Stony Brook, New York*

[c] *NSF National Center for Atmospheric Research, Boulder, Colorado*

[d] *National Centre for Atmospheric Science and Department of Meteorology, University of Reading, Reading, United Kingdom*

[e] *Department of Atmospheric Sciences, Texas A&M University, College Station, Texas*

*Corresponding author*: Gan Zhang, gzhang13@illinois.edu

# ABSTRACT

Links between tropical cyclone (TC) activity and the large-scale circulation, involving tropical expansion, the intertropical convergence zone (ITCZ), and vertical wind shear, are widely used to explain projected TC changes. We test whether these links act as emergent constraints, where present-day differences among models explain their differences in projected Northern Hemisphere TC activity. Across 16 examined model families, we screen 100 relationships between present-day circulation metrics and projected changes in TC frequency, timing, and location for 2020–2049 and 2070–2099. Of 16 relationships nominally significant in the near term, only one survives control of the false discovery rate. In that relationship ($r \approx 0.8$), families with stronger historical vertical wind shear between 10° and 20°N project smaller decreases in TC frequency. Combined with atmospheric reanalyses and model-based internal variability estimates, this relationship narrows the projected frequency change to −6% (−11% to −2%, 16th–84th percentile range) in the near term and −15% (−27% to −4%) in the late century. Its near-term significance depends on how models are grouped, and the constrained value depends on the TC detection scheme. Rather than representing local suppression of genesis by shear, the predictor reflects each model’s coupled mean state, featuring a relatively warm Indo-Pacific, cool North Atlantic, and southward-displaced ITCZ. This pattern differs from the tropical Pacific SST pattern implicated in the discrepancy between observed and simulated historical SST trends. Emergent constraints on TC projections may therefore arise from differences in model mean states rather than from the mechanisms of the mean TC response.

# 1. Introduction

Tropical cyclones (TCs) are among the most destructive weather hazards, and how their activity responds to climate forcings affects coastal risk and adaptation (IPCC 2023). While physical models broadly agree that the strongest storms will become more intense and wetter with warming, projections of other changes, notably global TC frequency, differ widely in magnitude and even in sign (Emanuel 2013; Knutson et al. 2020; Roberts et al. 2020; Sobel et al. 2021). Part of the spread arises from model resolution and formulation and from the algorithm used to detect TCs (Horn et al. 2014; Reed et al. 2015; Roberts et al. 2020; Bourdin et al. 2022). Without an accepted theory for what sets TC frequency, there is no physical basis for judging which models' projections are more credible (Sobel et al. 2021). While observational reconstructions provide useful observational constraints (Chand et al. 2022), they are sensitive to changes in the observing system and data assimilation (Jones et al. 2026) and are too short to test some projected changes against unforced internal variability (Knutson et al. 2019). Identifying which observable, present-day model properties govern a model's projection could therefore help narrow TC activity projections.

TC genesis is controlled by large-scale environmental conditions, such as the sea surface temperature (SST), vertical wind shear, mid-tropospheric humidity, and low-level vorticity (e.g., Gray 1968; Tippett et al. 2011), as well as by the upscale growth of convective disturbances, which depends strongly on model resolution and formulation. Spatiotemporal variations of favorable environmental conditions are in turn tied to the large-scale circulation. Within the tropics, natural variability and anthropogenic warming may weaken the ascending branches of the Hadley and Walker circulations (i.e., reducing large-scale ascent and bulk convective mass flux), leading to fewer convective disturbances, a larger mid-tropospheric saturation deficit, and fewer developing TCs (e.g., Zhao and Held 2012; Bell et al. 2013; Chand et al. 2022). A more poleward intertropical convergence zone (ITCZ) raises background vorticity and the number of TC precursors (Merlis et al. 2013; Ballinger et al. 2015; Hsieh et al. 2020), and volcanically forced ITCZ shifts move genesis regions with them (Pausata and Camargo 2019). Warming may also delay the seasonal migration of the ITCZ, shortening TC seasons and reducing TC formation (Zhang 2023), and changes in TC seasonality have been linked to the poleward migration of western North Pacific TCs (Feng et al. 2021).

TC activity may also extend poleward and farther inland as the climate warms (Studholme et al. 2022; Fu et al. 2026). Hadley-cell expansion has been linked to the observed poleward migration of genesis and lifetime-maximum-intensity (LMI) latitudes through a poleward redistribution of vertical wind shear (Kossin et al. 2014; Studholme and Gulev 2018; Sharmila and Walsh 2018; Studholme et al. 2022; Anjana and Kumar 2023). However, the changes in LMI latitude vary among basins and are strongly influenced by natural variability (Studholme and Gulev 2018; Lin et al. 2024). Extratropical processes also affect the Hadley circulation (e.g., Walker and Schneider 2006; Kang 2020) and TC activity (e.g., Zhang et al. 2016, 2021) via tropical-extratropical exchanges of momentum and mass materials. Common metrics of tropical width emphasize features associated with the Hadley circulation or the westerlies, but these features do not always change together (Zhang et al. 2021). While there is growing evidence for recent poleward circulation shifts across independent observations and reanalyses (Woollings et al. 2023; Di Girolamo et al. 2025), trend magnitudes and significance vary by hemisphere, metric, and dataset, and likely reflects natural variability as well as forcing (Davis and Birner 2017; Waugh et al. 2018; Grise et al. 2019). Which measure of expansion matters for TC activity, therefore, remains uncertain.

While large-scale changes are widely used to interpret changes in TC activity (e.g., Camargo et al. 2025), the roles of individual circulation features are hard to disentangle. For example, the Hadley circulation edge is tied to the ITCZ latitude (Kang and Lu 2012; Hilgenbrink and Hartmann 2018) and the ITCZ width (Byrne and Schneider 2016; Watt-Meyer and Frierson 2019). Although studies suggest TC latitudes are more closely tied to the ITCZ than to the Hadley-cell edge (Zhang et al. 2021; Anjana and Kumar 2023), it is unclear what aspects of the Hadley circulation are the most important for understanding and narrowing uncertainty in TC activity projections. Moreover, the relationships reviewed earlier were established from observed trends and variability, idealized experiments, and limited model simulations. Whether they also explain why models disagree about warming-induced responses is a separate, open question.

The emergent-constraint (EC) approach exploits relationships that emerge across a multi-model ensemble between an observable aspect of the present-day climate and a projected change (Hall and Qu 2006; Hall et al. 2019). Where such a relationship exists, observations of the present-day quantity can narrow the range of projections. The EC approach has been applied to the snow-albedo feedback (Hall and Qu 2006), cloud feedbacks (Klein and Hall 2015), Arctic sea-ice loss (Boé et al. 2009), the land carbon cycle (Wenzel et al. 2016; Cox et al. 2024), transient warming (Tokarska et al. 2020), and the large-scale circulation (Simpson et al. 2021; Chemke and Yuval 2023, 2026). Predictors range from climatological means to variability and trends, where the use of variability rests on the fluctuation–dissipation argument that the feedbacks involved in the system's response to forcing are related to those associated with internal fluctuations (Williamson et al. 2021). However, a credible EC requires more than a correlation: a physical mechanism common to the models must link the present-day quantity to the future response; differences in that quantity among models must govern the size of the response; and the quantity must be observed with an uncertainty small compared with the inter-model spread, and the relationship should hold out of sample (Hall et al. 2019; Brient 2020; Williamson et al. 2021). Each requirement can fail without the relationship itself revealing the failure (Caldwell et al. 2018; Sanderson et al. 2021).

These EC requirements are not always verified practically, and several limitations are now well documented. Screening many predictors produces correlations by chance, and constraints found this way can disagree with one another (Caldwell et al. 2014, 2018). Models share code, parameterizations and tuning choices, so the effective number of independent models is smaller than the ensemble size and apparent significance can be inflated (Knutti et al. 2013; Sanderson et al. 2015; Abramowitz et al. 2019; Kuma et al. 2023). Constraints can change across model generations (Schlund et al. 2020). A relationship can also mislead if all models share a structural error (Sanderson et al. 2021), or representing the observations by a single dataset understates the uncertainty of the constraint (Brient 2020). Accordingly, we design our analysis around these limitations (Section 2).

Applying the EC approach to weather extremes has been less common, but there are several recent examples. Most concern extreme precipitation, constrained by the observed sensitivity of extremes to interannual variability (O'Gorman 2012), by present-day rainfall intensity (Borodina et al. 2017), or by recently observed changes (Thackeray et al. 2022). Constraints on hot extremes draw on land–atmosphere coupling diagnostics (Sippel et al. 2017; Donat et al. 2018). These constraints now span global to continental scales (Paik et al. 2023; Shiogama et al. 2025). Compared to other quantities, weather extremes pose additional difficulties. Rare events make the projected change noisy, and their simulation depends on model resolution and the algorithm used to identify and track them. For TCs, multi-model studies have related the simulated present-day

TC climatology to the simulated large-scale environment (Camargo et al. 2020, 2025), and observations have mainly been used to correct model biases rather than in emergent relationships. Notably, coupled-model SST biases may distort assessments of near-term TC risk (Sobel et al. 2023). Coupled and atmosphere-only versions of the same models project different TC changes (Wang et al. 2025). Constraining the South Pacific sea surface temperature (SST) pattern before downscaling turned a statistically insignificant change in cyclogenesis into a 55% reduction (Dutheil et al. 2020). To our knowledge, however, the previously proposed circulation mechanisms have not been tested as emergent constraints on TC projections while accounting for model interdependence and observational uncertainty across TC metrics.

This study tests whether the circulation–TC relationships proposed in the literature (Table 1) act as emergent constraints on Northern Hemisphere TC projections. These relationships hold within one climate. To act as an emergent constraint, a present-day difference among models must also affect how much the environment changes, including the predictor itself, or how strongly TCs respond to that change (Table 1). The initial screen of relationships assumes neither, and Section 5c examines the surviving relationship. We use coupled simulations from the Coupled Model Intercomparison Project 6 (CMIP6; Eyring et al. 2016), the High-Resolution Model Intercomparison Project (HighResMIP; Haarsma et al. 2016) and the high-resolution Community Earth System Model experiments (CESM-HR, MESACLIP project; Chang et al. 2020, 2026). We focus on zonally averaged circulation and Northern Hemisphere TCs, because Southern Hemisphere observations are more uncertain early in our analysis period. To address the EC limitations reviewed earlier, related models are collapsed into families, observational uncertainty is estimated from three reanalyses, and the false-discovery rate is controlled across all predictor–target pairs. We address the following questions:

(1) Do the circulation controls proposed in the literature appear as emergent relationships, that is, as links across models between present-day circulation and projected TC changes?

(2) How much does the evidence for these relationships depend on counting related models as independent, and on how many relationships are tested?

(3) For any relationship that remains, how robust is it, and how much does the observed circulation narrow projections of Northern Hemisphere TC activity?

The remainder of this paper is organized as follows: Section 2 describes the datasets and methods. Section 3 evaluates the simulated circulation and TCs and their projected changes.

Sections 4 and 5 evaluate and eliminate potential constraints and show the resulting constraint on future TC activity. Section 6 summarizes and discusses the findings.

| | Hypothesis | Proposed mechanism | Possible link to the projected change | Evidence base | Key references |
| --- | --- | --- | --- | --- | --- |
| H1 | Tropical ascent / ITCZ strength → TC frequency | Weaker ascent: fewer disturbances, drier mid-troposphere | Present-day ascent may set how much ascent weakens and how many disturbances are lost | Single-model warming experiments; observational and reconstructed data | Bell et al. 2013; Zhang and Wang 2013; Chand et al. 2022 |
| H2 | ITCZ latitude → frequency and genesis latitude | Poleward ITCZ: higher vorticity, more seeds, broader moist zone; genesis follows the ITCZ | The present-day ITCZ position may set how far it shifts and how strongly vorticity and seeding respond | Aquaplanet simulations; forced (volcanic) shifts; paleoclimate evidence | Merlis et al. 2013; Ballinger et al. 2015; Burnett et al. 2021; Chavas and Reed 2019; Hsieh et al. 2020; Zhang et al. 2021; Pausata and Camargo 2019 |
| H3 | Hadley-cell edge / tropical width → genesis and LMI latitude | Expansion moves favorable conditions poleward | A wider present-day Hadley cell may expand more, moving favorable conditions farther poleward | Observed trends and reanalyses | Kossin et al. 2014; Studholme and Gulev 2018; Sharmila and Walsh 2018; Anjana and Kumar 2023 |
| H4 | Meridional shear distribution → frequency, genesis and LMI latitude | Shear suppresses genesis and intensification; low-shear zones migrate | Stronger present-day shear may come with larger shear reductions where TCs form, or with genesis closer to being shear-limited | Genesis indices; observed variability and trends | Tippett et al. 2011; Kossin et al. 2014; Zhang et al. 2021; Camargo et al. 2020, 2025 |

Table 1. Proposed relationships between the circulation and TC activity.

## 2. Data and Methods

### *a. Observational Data, Simulations, and Model Families*

We derive observational estimates of atmospheric circulation from three reanalysis datasets, ERA5 (Hersbach et al. 2020), JRA-3Q (Kosaka et al. 2024) and MERRA-2 (Gelaro et al. 2017). These reanalyses differ in forecast model, assimilation method, and resolution. Using all three avoids the understated uncertainty of a single-dataset constraint (Brient 2020), and their spread informs the observational uncertainty (Section 2d). The reanalysis data of May–November 1980–2009 are mapped to a common 1° grid and processed with the same code as the models. We use the International Best Track Archive for Climate Stewardship (IBTrACS; Knapp et al. 2010; Gahtan et al. 2024) dataset to evaluate the simulated TC climatology and exclude models with unrealistically low TC frequency.

We analyze 65 coupled simulations (64 with TC tracks) from 26 configurations of 16 model families (Table 2). They comprise CMIP6 historical simulations continued under SSP5-8.5 (Eyring et al. 2016; O'Neill et al. 2016) and HighResMIP hist-1950 simulations continued under highres-future forcings to 2050 (Haarsma et al. 2016), including several resolutions of the same model. We also analyze the CESM-HR MESACLIP ensemble members, historical through 2005 and RCP8.5 thereafter (Castruccio et al. 2024), nine of which have the 6-hourly output needed for tracking. Each historical run is paired with its own future continuation, and models with fewer than 15 Northern Hemisphere TCs per season are excluded (only MIROC-ES2L, which provides one run; Supplementary Text S1). The historical period is 1980–2009, near-term projections cover 2020–2049, and late-century projections cover 2070–2099. The late-century projections are available for CMIP6 and MESACLIP only. Circulation quantities are May–November means of monthly data on the same 1° grid. To separate the roles of the interactive, coupled ocean, we also examine the corresponding AMIP simulations, which are forced by observed SST and sea ice (Eyring et al. 2016), for the 15 models in 13 families that have them (none exists for MESACLIP). Finally, SSP5-8.5 and RCP8.5 are high-warming scenarios (Hausfather and Peters 2020), and we use them because SSP5-8.5 is the HighResMIP forcing and strong forcing maximizes the forced response, which helps in understanding the changes.

Because climate models that share components tend to share biases (Kuma et al. 2023), runs are averaged within each configuration, and configurations within each family are averaged, without weighting. This ensures that each model family counts once in every EC regression. The default family grouping (16 families) joins configurations of the same model. A strict family grouping (11 families) also merges models that share an atmospheric model: CAM-based (CESM,

CMCC, NorESM2, TaiESM1), ECHAM-based (MPI-ESM1-2, NESM3) and Unified Model-based (HadGEM3-GC31, ACCESS-CM2) models. A shared atmospheric model does not guarantee similar TCs (Reed et al. 2015). In the examined ensemble, the mean difference between families that share an atmospheric model is 31% of that between other pairs for present-day tropical shear, but 69% (near term) and 92% (late century) for the projected frequency change. The stricter grouping therefore serves as a sensitivity test.

| Configuration | Source | Runs (hist./near/late) | Atmosphere: model, grid (spacing) | Ocean: model, grid (spacing) | TCs per season |
|---|---|---|---|---|---|
| ACCESS-CM2[c,†] | CMIP6 | 3 / 3 / 3 | MetUM GA7.1, N96 (1.88° × 1.25°) | MOM5, tripolar (1°) | 32.0 |
| BCC-CSM2-MR[†] | CMIP6 | 1 / 1 / 1 | BCC-AGCM3-MR, T106 (1.13°) | MOM4 (1°; 1/3° at 10°S–10°N) | 73.4 |
| CESM1.3-HR[a,‡] | MESACLIP | 9 / 9 / 9 | CAM5, ne120 spectral element (≈0.25°) | POP2 (0.1°) | 83.7 |
| *CMCC*[a] | | | | | |
| CMCC-CM2-SR5[†] | CMIP6 | 1 / 1 / 1 | CAM5.3, finite volume (1.25° × 0.94°) | NEMO3.6, ORCA1 (1°; 1/3° in tropics) | 32.6 |
| CMCC-ESM2 | CMIP6 | 1 / 1 / 1 | CAM5.3, finite volume (1.25° × 0.94°) | NEMO3.6, ORCA1 (1°; 1/3° in tropics) | 31.6 |
| *CNRM-CM6* | | | | | |
| CNRM-CM6-1 | HighResMIP | 1 / 1 / – | ARPEGE 6.3, T127 (1.41°) | NEMO3.6, eORCA1 (1°) | 72.9 |
| CNRM-CM6-1-HR[†] | HighResMIP | 1 / 1 / – | ARPEGE 6.3, T359 (0.50°) | NEMO3.6, eORCA025 (0.25°) | 71.5 |
| *EC-Earth3* | | | | | |
| EC-Earth3[†] | CMIP6 | 8 / 8 / 8 | IFS cy36r4, TL255 (0.70°) | NEMO3.6, ORCA1 (1°; 1/3° in tropics) | 29.2 |
| EC-Earth3P | HighResMIP | 2 / 2 / – | IFS cy36r4, TL255 (0.70°) | NEMO3.6, ORCA1 (1°; 1/3° in tropics) | 29.0 |
| EC-Earth3P-HR | HighResMIP | 2 / 2 / – | IFS cy36r4, TL511 (0.35°) | NEMO3.6, ORCA025 (0.25°) | 41.9 |
| GISS-E2-1-G | CMIP6 | 1 / 1 / 1 | GISS-E2.1 (2.5° × 2.0°) | GISS Ocean GO1 (1°) | 25.0 |
| *HadGEM3-GC31*[c] | | | | | |
| HadGEM3-GC31-LL[†] | HighResMIP | 8 / 4 / – | MetUM GA7.1, N96 (1.88° × 1.25°) | NEMO GO6.0, eORCA1 (1°; 1/3° in tropics) | 46.6 |

| Configuration | Source | Runs (hist./near/late) | Atmosphere: model, grid (spacing) | Ocean: model, grid (spacing) | TCs per season |
| --- | --- | --- | --- | --- | --- |
| HadGEM3-GC31-MM[†] | HighResMIP | 3 / 3 / – | MetUM GA7.1, N216 (0.83° × 0.56°) | NEMO GO6.0, eORCA025 (0.25°) | 91.9 |
| HadGEM3-GC31-HM | HighResMIP | 2 / 2 / – | MetUM GA7.1, N512 (0.35° × 0.23°) | NEMO GO6.0, ORCA025 (0.25°) | 95.9 |
| HadGEM3-GC31-HH | HighResMIP | 1 / 1 / – | MetUM GA7.1, N512 (0.35° × 0.23°) | NEMO GO6.0, eORCA12 (1/12°) | 97.8 |
| IPSL-CM6A-LR | CMIP6 | 1 / – / 1 | LMDZ NPv6 (2.5° × 1.27°) | NEMO-OPA, eORCA1.3 (1°) | 60.1 |
| KIOST-ESM[†] | CMIP6 | 1 / 1 / 1 | GFDL-AM2.0, cubed sphere C48 (≈2°) | MOM5, tripolar (1°) | 77.0 |
| MIROC6[†] | CMIP6 | 3 / 3 / 3 | CCSR AGCM, T85 (1.41°) | COCO4.9, tripolar (1°) | 59.6 |
| *MPI-ESM1-2*[b] | | | | | |
| MPI-ESM1-2-LR[†] | CMIP6 | 4 / 4 / 4 | ECHAM6.3, T63 (1.88°) | MPIOM1.63, GR1.5 (1.5°) | 16.6 |
| MPI-ESM1-2-HR[†] | HighResMIP | 1 / 1 / – | ECHAM6.3, T127 (0.94°) | MPIOM1.63, TP04 (0.4°) | 19.4 |
| MPI-ESM1-2-XR | HighResMIP | 1 / 1 / – | ECHAM6.3, T255 (0.47°) | MPIOM1.63, TP04 (0.4°)[§] | 17.3 |
| MRI-ESM2-0[†] | CMIP6 | 5 / 5 / 5 | MRI-AGCM3.5, TL159 (1.13°) | MRI.COM4.4 (1° × 0.5°; 0.3° near equator) | 54.4 |
| NESM3[b,†] | CMIP6 | 1 / 1 / 1 | ECHAM6.3, T63 (1.88°) | NEMO3.4, ORCA1 (1°; 1/3° in tropics) | 23.0 |
| *NorESM2*[a] | | | | | |
| NorESM2-LM[†] | CMIP6 | 1 / 1 / 1 | CAM-OSLO, finite volume (2.5° × 1.88°) | MICOM (1°) | 18.9 |
| NorESM2-MM | CMIP6 | 1 / 1 / 1 | CAM-OSLO, finite volume (1.25° × 0.94°) | MICOM (1°) | 33.3 |
| TaiESM1[a,†] | CMIP6 | 1 / 1 / 1 | TaiAM1, finite volume (1.25° × 0.94°) | POP2 (≈1°) | 34.5 |
| Total: 26 configurations, 16 families†† | | 64 / 59 / 42 | | | |

[a,b,c] Merged in the strict grouping into CAM-based (a), ECHAM-based (b) and Unified Model–based (c) families, giving 11 families.

[†] Has an AMIP counterpart used in the coupled–AMIP comparison (15 models in 13 families).

[† †] IPSL-CM6A-LR has no near-term TC change, thus 15 families near-term and 14 late (10 strict).

[‡] Historical period 1980–2005. Ten ensemble members, one of which lacks the 6-hourly output needed for tracking and is used for circulation statistics only. Run totals count the nine tracked members.

Table 2. Coupled model configurations and the 16 families used in the analysis. Configurations listed under an italic heading form one family. Runs are the numbers of simulations with TC tracks for the historical period (1980–2009) and with projected TC changes for the near-term (2020–2049) and late-century (2070–2099) windows. Atmospheric and oceanic grids are from the model metadata; values in parentheses are approximate horizontal grid spacings. TCs per season is the mean number of Northern Hemisphere TCs from May to November in the historical period, averaged across runs.

## *b. Tropical Cyclone Detection*

TCs are identified with the TRACK algorithm (Hodges et al. 2017) applied to 6-hourly output, using published tracks for HighResMIP (Roberts et al. 2020), CMIP6, and MESACLIP. The algorithm tracks relative vorticity averaged over 850–600 hPa and truncated to T63. For CMIP6, which provides too few levels and has lower resolution, 850-hPa vorticity is truncated to T42 and tracked. Maxima exceeding $5 \times 10^{-6}$ $s^{-1}$ are linked into tracks if they last at least 2 days. A track is classified as a TC if it begins equatorward of 30°N and if, for at least four consecutive 6-hourly steps over the ocean, the T63 850-hPa vorticity exceeds $6 \times 10^{-5}$ $s^{-1}$, the 850-hPa minus 250-hPa vorticity exceeds $6 \times 10^{-5}$ $s^{-1}$ (a warm core), and a vortex center is present at each level checked (only 850, 500, and 250 hPa for CMIP6). Along each track, the maximum wind speed is located within 6° of the vortex center and the minimum sea level pressure within 5°. Genesis is the first track point, which can precede the TC phase. As a sensitivity test, we also use the first point meeting the TC criteria (Supplementary Text S4). A TC is counted if its genesis occurs during May–November. TempestExtremes tracks (Ullrich and Zarzycki 2017; Ullrich et al. 2021), available for HighResMIP and MESACLIP, were also used to provide a sensitivity check.

## *c. Tropical Cyclone and Circulation Metrics*

We analyze the projected fractional changes in Northern Hemisphere seasonal TC frequency, and absolute changes in mean genesis latitude, genesis day of year, and latitude of lifetime maximum intensity (LMI). LMI is the maximum wind speed during the warm-core phase of a track (10-m wind for HighResMIP and MESACLIP, 850-hPa wind for CMIP6), which excludes maxima reached after extratropical transition. Because limited resolution prevents models from simulating intense storms (Davis 2018), intensity itself is not a target of our analysis.

Large-scale circulation diagnostics are 30-year means of May-November values (Table 3). Zonal-mean meridional streamfunction was calculated following Oort and Yienger (1996) and then used to derive ITCZ metrics and Hadley cell strength and edge latitudes. Zonal-mean zonal wind fields were used to evaluate vertical wind shear and midlatitude and subtropical jets. While historical trends can produce physically meaningful emergent constraints (Hall et al. 2019), we exclude them based on the trend analysis of the MESACLIP ensemble. The trend spread in MESACLIP, which share identical model and forcings, exceeds the spread of the same trends across model families (Supplementary Text S4). Therefore, such trends in single simulations are unlikely to carry detectable information about structural differences between models.

| **Group** | **Predictor** | **Definition** | **Variants** | ***n*** |
| --- | --- | --- | --- | --- |
| *Hadley cell* | Strength | Maximum (northern cell) and minimum (southern cell) of $\psi$ over 30°S–30°N and 200–900 hPa | NH, SH | 2 |
| | Edge, surface wind | Latitude where $[u_{\mathrm{s}}] = 0$: first zero crossing poleward of the strongest surface easterlies (located within 5°–30°), searched to 60° (Adam et al. 2018) | NH, SH | 2 |
| | Edge, $\psi_{500}$ | Poleward zero crossings of $\psi(\varphi, 500\ \mathrm{hPa})$: first zero crossing poleward of each cell's extremum (extrema within 0°–30°, crossings within 40°S–40°N; Adam et al. 2018) | NH, SH | 2 |
| *ITCZ* | Latitudes of $\psi$ extrema | $\varphi_{\mathrm{max}}$ and $\varphi_{\mathrm{min}}$: latitudes of the maximum and minimum of $\psi(\varphi, p)$ within 25°S–25°N | $p = 500, 850$ hPa | 4 |
| | Latitude | Zero crossing of $\psi(\varphi, p)$ between $\varphi_{\mathrm{min}}$ and $\varphi_{\mathrm{max}}$ | $p = 500, 850$ hPa | 2 |
| | Width | $\varphi_{\mathrm{max}} - \varphi_{\mathrm{min}}$ | $p = 500, 850$ hPa | 2 |
| | Strength | $\omega_{\mathrm{ITCZ}} = -g[\psi(\varphi_{\mathrm{max}}) - \psi(\varphi_{\mathrm{min}})] / [2\pi a^2(\sin\varphi_{\mathrm{max}} - \sin\varphi_{\mathrm{min}})]$ (Byrne et al. 2018) | $p = 500, 850$ hPa | 2 |

| **Group** | **Predictor** | **Definition** | **Variants** | ***n*** |
| --- | --- | --- | --- | --- |
| *Westerlies* | Latitude | $φ_{jet}$: latitude of the maximum of $[u](φ, 200\ hPa)$ within 25°–75°, refined by a quadratic fit about the maximum | NH, SH | 2 |
| | Speed | $[u](φ_{jet}, 200\ hPa)$ | NH, SH | 2 |
| | Subtropical-jet edge | Southernmost latitude within 0°–40°N at which $[u](φ, p)$ equals the threshold | 200 hPa, 10 m $s^{-1}$; 500 hPa, 5 m $s^{-1}$ | 2 |
| *Shear* | Vertical wind shear | $[\lvert V_{200} - V_{850} \rvert]$, cos φ–weighted over the band, where $V_{200}$ and $V_{850}$ are the May–November mean wind vectors at each grid point | 0°–10°N, 10°–20°N, 25°–35°N | 3 |
| Total | | | | 25 |

Table 3. Circulation metrics. ψ is the zonal-mean meridional mass streamfunction (Oort and Yienger 1996), positive in the northern cell; square brackets denote a zonal mean; $u_s$ is the near-surface zonal wind; V is the horizontal wind vector; φ is latitude, g the gravitational acceleration and a is Earth’s radius. Each predictor is computed from the May–November mean of each year and averaged over 1980–2009. Except for the Hadley-cell strength, which is the grid-point extremum, extrema and zero crossings of ψ are located on a cubic-spline fit to the latitude profile. With four TC targets the 25 predictors give the 100 tests of section 4. For MESACLIP, the near-surface wind is the lowest-model-level zonal wind; for TaiESM1 and NorESM2, which provide none, it is the 1000-hPa zonal wind. Excluding them moves no screened relationship across $p = 0.05$).

### *d. Emergent Constraints and Robustness Checks*

For each predictor–target pair we regress the family-mean change on the family-mean predictor. The observed predictor is the mean of the three atmospheric reanalyses, with an uncertainty combining their spread and the internal variability of a 30-yr mean estimated from the MESACLIP members. Following Bowman et al. (2018) and Cox et al. (2024), the constrained distribution combines the regression's prediction uncertainty with the observational uncertainty, and the reduction in uncertainty is presented as the percent change between constrained and unconstrained standard deviations (Paik et al. 2023; Shiogama et al. 2025). We report the median and 16th–84th percentiles, which correspond to ±1 standard deviation for a normal distribution (Cox et al. 2018), and also give 5th–95th percentiles.

We screen all 100 combinations of the 25 circulation predictors and 4 TC metrics, testing each cross-family correlation against zero with a two-sided t-test. Because the tests are many and correlated, we control the false-discovery rate across all tests (Benjamini and Hochberg 1995) and retain a relationship only if its adjusted p value (q) is below 0.10. Each retained relationship is then tested for robustness (Table 4; Supplementary Text S2): (i) refitting by omitting each family in turn, requiring the correlation to remain significantly different from zero ($p < 0.05$) for every omission; (ii) a perfect-model test in which each family in turn serves as the truth, requiring 68%-interval coverage near 0.68 and smaller errors than the ensemble mean; (iii) the late-century change, requiring the same sign and $q < 0.10$; (iv) normalizing each run's change by, or controlling for, its global-mean warming, requiring the same sign and $p < 0.05$; (v) the strict family grouping, requiring $q < 0.10$; and (vi) with TempestExtremes targets for the 11 HighResMIP and MESACLIP configurations, requiring the same sign and $p < 0.05$. For test (iv), warming is the change in global-mean near-surface air temperature between the same 30-yr windows. Each run's frequency change is divided by its warming before averaging, and the partial correlation is computed across family means.

## 3. Simulated Circulation and Tropical Cyclone Activity

We first evaluate the present-day circulation and TC activity of the model families against observations and then describe their projected changes. The values are means across families, and differences are tested across families. These results establish model fidelity and provide context for the subsequent EC analysis.

### *a. Present-day Climatology*

The models reproduce the main features of the May–November zonal-mean circulation, but with systematic biases in the tropical winds (Figure 1). The cross-equatorial Hadley cell, which dominates the overturning in this season, has nearly the observed strength, whereas the weaker Northern Hemisphere summer cell is 14% too strong (12 of 15 families, $p = 0.008$; Figure 1a). The Hadley cell edges lie within 1° of the reanalyses, and the ITCZ sits at the observed latitude (12.2° against 12.3°N at 850 hPa, $p = 0.83$). The ITCZ has the observed width, although the low-level overturning maxima on either side lie 1°–2° too far south ($p = 0.02$). The 200-hPa tropical easterlies are too weak between 10°S and 20°N, whereas the low-level winds are unbiased (Figure 1d). The Northern Hemisphere jet has the observed speed and lies 0.8° poleward of the observed latitude ($p = 0.11$), but the 10 m $s^{-1}$ isotach at 200 hPa on its equatorward flank is displaced 2.4° equatorward ($p = 0.001$). Between 10°N and 20°N, where many TCs form, the multi-family mean shear is close to the observed 11.1 m $s^{-1}$, but individual families range from about 9 to 14 m $s^{-1}$ (Figure 1g). The observed value of every circulation metric lies within the family range (not shown), so the EC application requires no extrapolation.

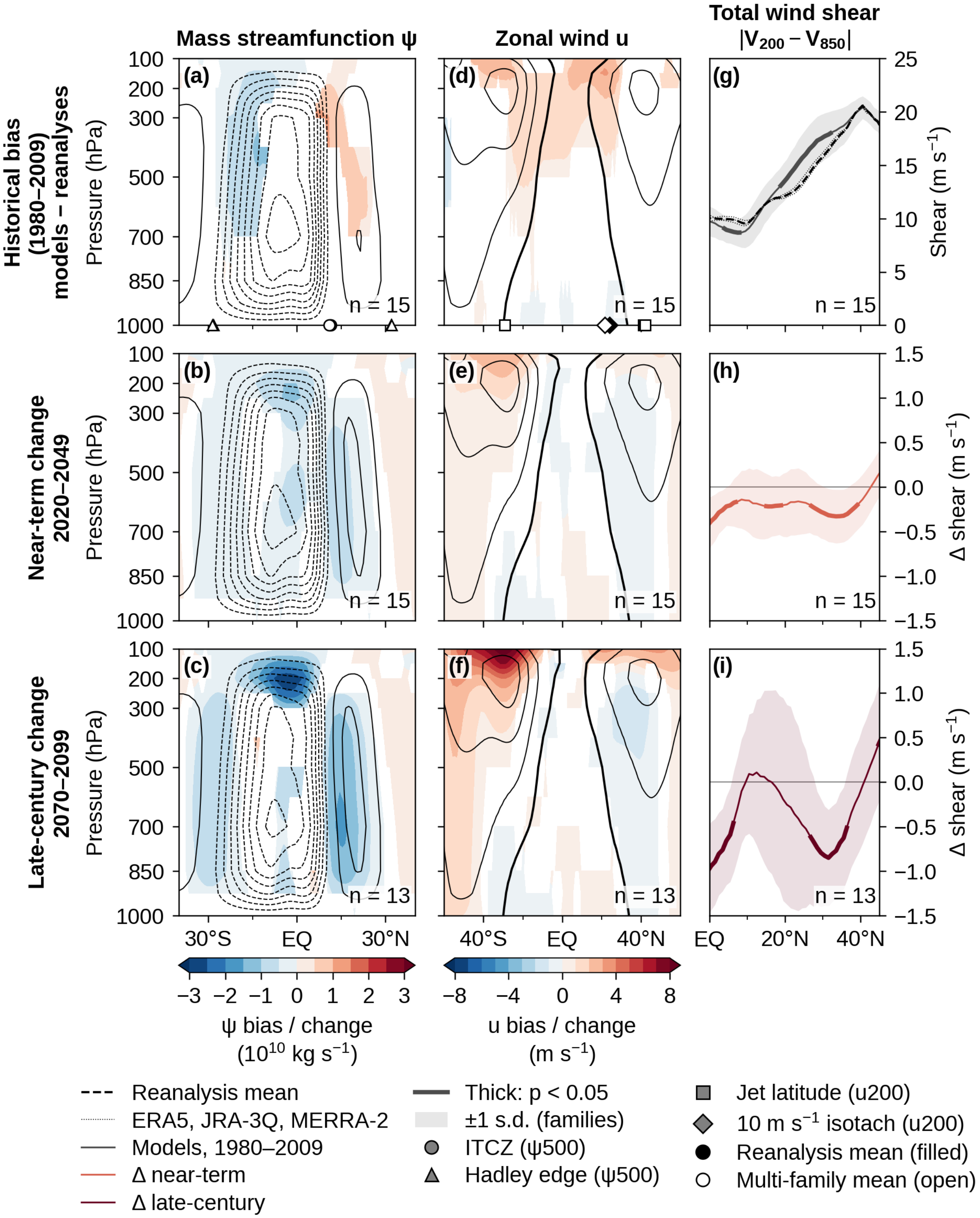

Fig.1. May–November zonal-mean mass streamfunction (left), zonal wind (center), and total vertical wind shear (right). Vertical wind shear is defined as the zonal mean of the magnitude of the 200–850-hPa vector wind difference. (a),(d),(g) Present-day (1980–2009) bias of the multifamily mean relative to the mean of ERA5, JRA-3Q, and MERRA-2. (b),(e),(h) Near-term (2020–2049) and (c),(f),(i) late-century (2070–2099) changes relative

to 1980–2009. Contours show the reanalysis mean in (a) and (d) and the present-day multifamily mean in (b), (c), (e), and (f). Streamfunction contours are drawn every $2 \times 10^{10}$ kg $s^{-1}$, with negative values dashed and the zero contour omitted. The dashed cell spanning the equator is the cross-equatorial southern Hadley cell. Zonal-wind contours are drawn every 10 m $s^{-1}$, with the zero contour thickened. Shading in (a)–(f) is shown only where the bias or change is significant ($p < 0.05$, two-sided t test across families). In (g), the solid gray line and shading show the multifamily mean ±1 standard deviation across families, and the dashed and dotted black lines show the reanalysis mean and the individual reanalyses. In (h) and (i), the lines and shading show the multifamily mean change ±1 standard deviation. Thick segments in (g)–(i) mark significant biases or changes. Symbols on the lower axes of (a) and (d) mark the latitudes of the ITCZ (circles), Hadley-cell edges (triangles), the jets (squares), and the 10 m $s^{-1}$ isotach (diamonds), for the reanalysis mean (filled) and the multifamily mean (open). All panels use 15 families except the late-century changes, which use 13 because circulation output for one of the 14 late-century families (MPI-ESM1-2) ends in 2054.

On average, the models on average reproduce the observed TC frequency and genesis latitude, but the spread in frequency among models is large, and the models fail to produce intense storms (Figure 2). The model families simulate ~48 storms per May–November season (range 18–84). The model mean is not significantly biased relative to the IBTrACS records (1980–2009), which report 54 storms per season that form equatorward of 30°N, last at least 2 days, and reach tropical-storm strength. However, counting systems of at least 25 kt raises the observed number to 61 and suggests the model mean is biased low ($p = 0.06$). Simulated mean genesis latitude matches the observed mean latitude (~13.8°N, $p = 0.91$), but simulated genesis occurs about 5 days later than observed ($p = 0.01$). The LMI of simulated storms is much weaker than observed, a well-documented consequence of limited resolution (Camargo and Wing 2016; Davis 2018; Roberts et al. 2020). The LMI latitude lies poleward relative to the observed latitude (21.7° against 19.9°N, $p = 0.01$). TRACK applied to the JRA-3Q reanalysis yields 75 TCs per season, more than IBTrACS, and an LMI latitude of 21.1°N, close to the models. Against storms tracked the same way, the models therefore underestimate TC frequency, and part of their LMI-latitude offset may reflect procedure differences between storm tracking and best-track measurements. Because model and observed intensities are not directly comparable, our EC analyses do not target storm intensity.

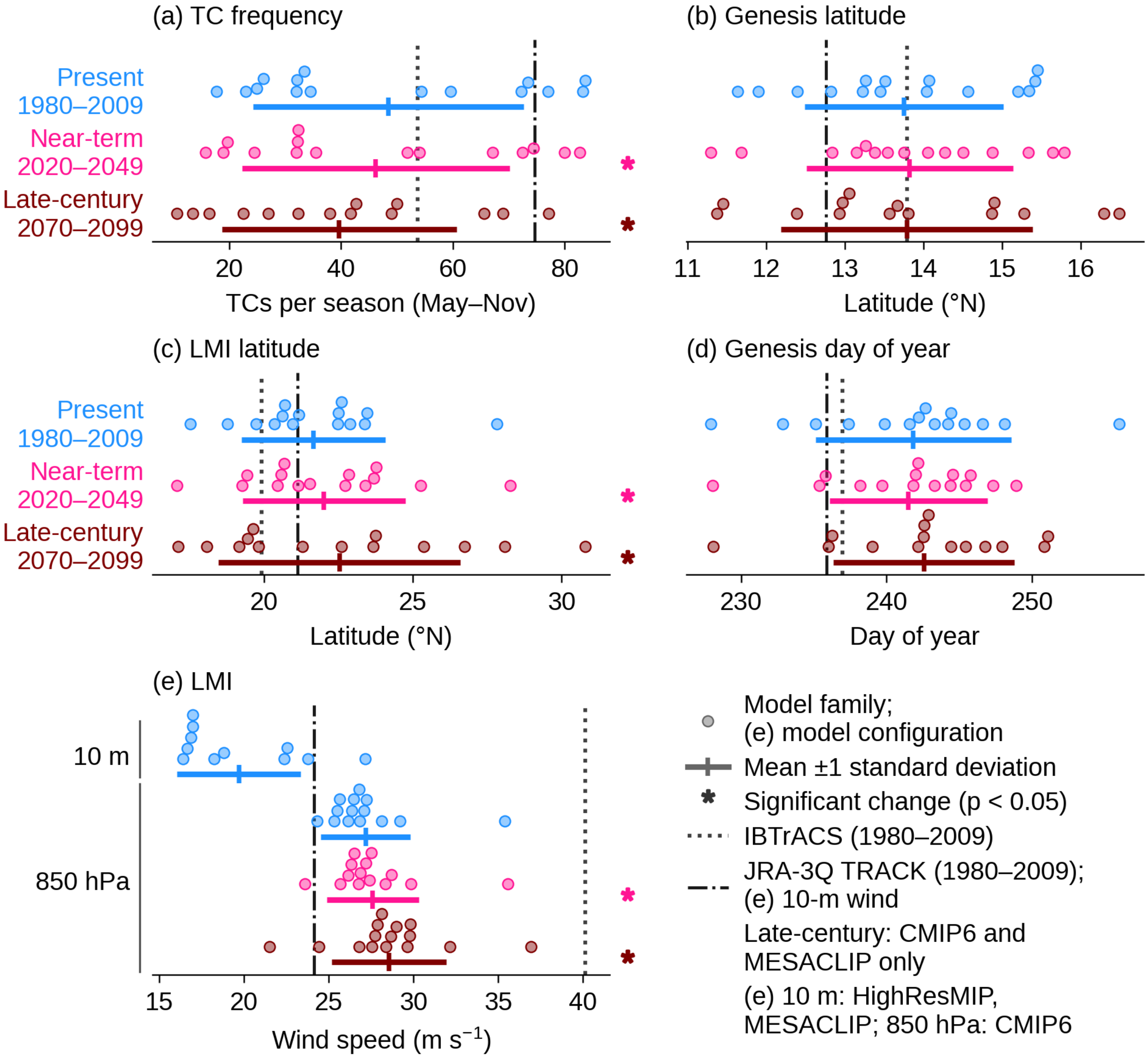

Fig. 2. Distributions of Northern Hemisphere (a) TC frequency per May–November season, (b) mean genesis latitude, (c) mean latitude of lifetime maximum intensity (LMI), (d) mean genesis day of year, and (e) present-day mean LMI. In (a)–(d), each dot is one model family, in rows for 1980–2009 (blue; 15 families), 2020–2049 (pink; 15 families), and 2070–2099 (maroon; 14 families, CMIP6 and MESACLIP only). In (e), each dot is one model configuration, with rows separated by the wind the tracks record: 10 m in HighResMIP and MESACLIP (1980–2009; 11 configurations) and 850 hPa in CMIP6 (1980–2009, 14 configurations; 2020–2049, 14; 2070–2099, 15), colored by period as in (a)–(d). Dots with nearly equal values are stacked. In each row, the vertical tick marks the mean, and the horizontal bar marks the mean ±1 standard deviation. Dotted lines mark IBTrACS values for 1980–2009, counting storms that form equatorward of 30°N, last at least 2 days, and reach tropical-storm strength. Dash-dotted lines mark JRA-3Q reanalysis TCs tracked with TRACK over 1980–2009 and defined as for the models. Observed LMI in (e) is the 1-min sustained wind reported by U.S. agencies, whereas model LMI is the maximum grid-point wind near the storm center in 6-hourly output during the warm-core phase of the track. Asterisks to the right of a row mark future means that differ significantly from the 1980–2009 mean of the same families or, in (e), configurations ($p < 0.05$, paired t test).

## *b. Projected Changes*

The projected circulation changes follow the established response to warming and grow from the near term (2020–2049) to the late century (2070–2099) (Figure 1). The Hadley circulation expands with the Southern Hemisphere edge moving poleward in every family by 0.4° (2020–2049) and 1.3° (2070–2099), and the Northern Hemisphere edge by 0.4° and 0.9°. The Northern Hemisphere summer cell weakens in every family, by 9% and 21%, consistent with CMIP6 projections in which the cell weakens below the upper troposphere but strengthens aloft (Zheng et al. 2026), while the strength of the cross-equatorial cell changes by less than 2%. The ITCZ latitude diagnosed from the 850-hPa streamfunction shifts poleward in every family, by 0.6° and 1.6° ($p < 0.001$). The 200-hPa Northern Hemisphere jet shifts poleward by 0.7° and 1.0° ($p < 0.001$) and weakens slightly (by 0.2 and 0.4 m $s^{-1}$; $p = 0.02$ and 0.07), consistent with the robust poleward jet shifts in boreal autumn and weaker shifts in boreal summer (Barnes and Polvani 2013; Simpson et al. 2014).

VWS decreases in the subtropics (25°–35°N) by 0.3 m $s^{-1}$ in the near term and 0.7 m $s^{-1}$ in the late century ($p \leq 0.003$) and near the equator (0°–10°N) by 0.2 and 0.5 m $s^{-1}$ ($p \leq 0.003$). Between 10° and 20°N, the zonal-mean change is small in the near term (-0.2 m $s^{-1}$, $p = 0.03$) and absent by the late century (+0.01 m $s^{-1}$, $p = 0.98$). However, this near-zero late-century change conceals opposing regional changes (Fig. 3b). VWS increases over the North Atlantic sector (280°–345°E), most strongly over the Caribbean, by 1.0 m $s^{-1}$ on average (8 of 13 model families, $p = 0.13$), and decreases by 0.7 m $s^{-1}$ over the western North Pacific (11 of 13, $p < 0.001$). A similar pattern was attributed to a weakening Pacific Walker circulation (Vecchi and Soden 2007). The forced change at 10°–20°N is also small compared with the present-day differences among families. The standard deviation across families is 1.6 m $s^{-1}$ for present-day shear but only 0.3 and 0.9 m $s^{-1}$ for its near-term and late-century changes.

Future simulations generally produce fewer TCs, and the storms reach their peak intensity at higher latitudes. Northern Hemisphere TC frequency decreases by 5.8 ± 6.7% in the near term ($p = 0.005$) and by 12.5 ± 18.1% in the late century ($p = 0.02$). In these periods, 12 of 15 and 11 of 14 model families project fewer storms, respectively (Fig. 2a). The decrease is at $p<0.10$ level in the north Indian Ocean (−11% and −13%), the Northwestern Pacific (−6% and −10%), and the North Atlantic (−9% and −33%). It is not significant in the Northeastern Pacific (−2% and −4%) (Figs. 3c,d). The LMI latitude moves poleward by 0.35° in the near term ($p = 0.04$) and 1.2° in the late century ($p = 0.03$) (Fig. 2c). The CMIP6 LMI at 850 hPa increases by 1.6% ($p < 0.01$) and 6.4% ($p < 0.001$) (Figure 2e). These changes agree with previous findings of fewer TCs (Knutson et al. 2010, 2020; Bell et al. 2013) and a poleward migration of LMI (Kossin et al. 2014; Studholme and Gulev 2018), although some studies that use downscaling with assumed TC seeds (Emanuel 2013) and a high-resolution model (Vecchi et al. 2019) project more TCs. Meanwhile, mean genesis latitude shifts by less than 0.2° despite the poleward ITCZ shift ($p \geq 0.38$), and genesis timing shifts by less than 1 day ($p \geq 0.57$) (Figs. 2b,d).

The families disagree considerably on the magnitude of these changes. The projected frequency change ranges from −21% to +3% in the near term and from −41% to +21% in the late century, and three families (ACCESS-CM2, CMCC, and TaiESM1) project an increase in each period. In both periods, the intermodel standard deviation exceeds the magnitude of the mean change. The spread grows mainly because the forced response grows, although the late-century ensemble also lacks HighResMIP. Sections 4 and 5 examine whether aspects of the present-day circulation that are known to influence TCs explains this spread.

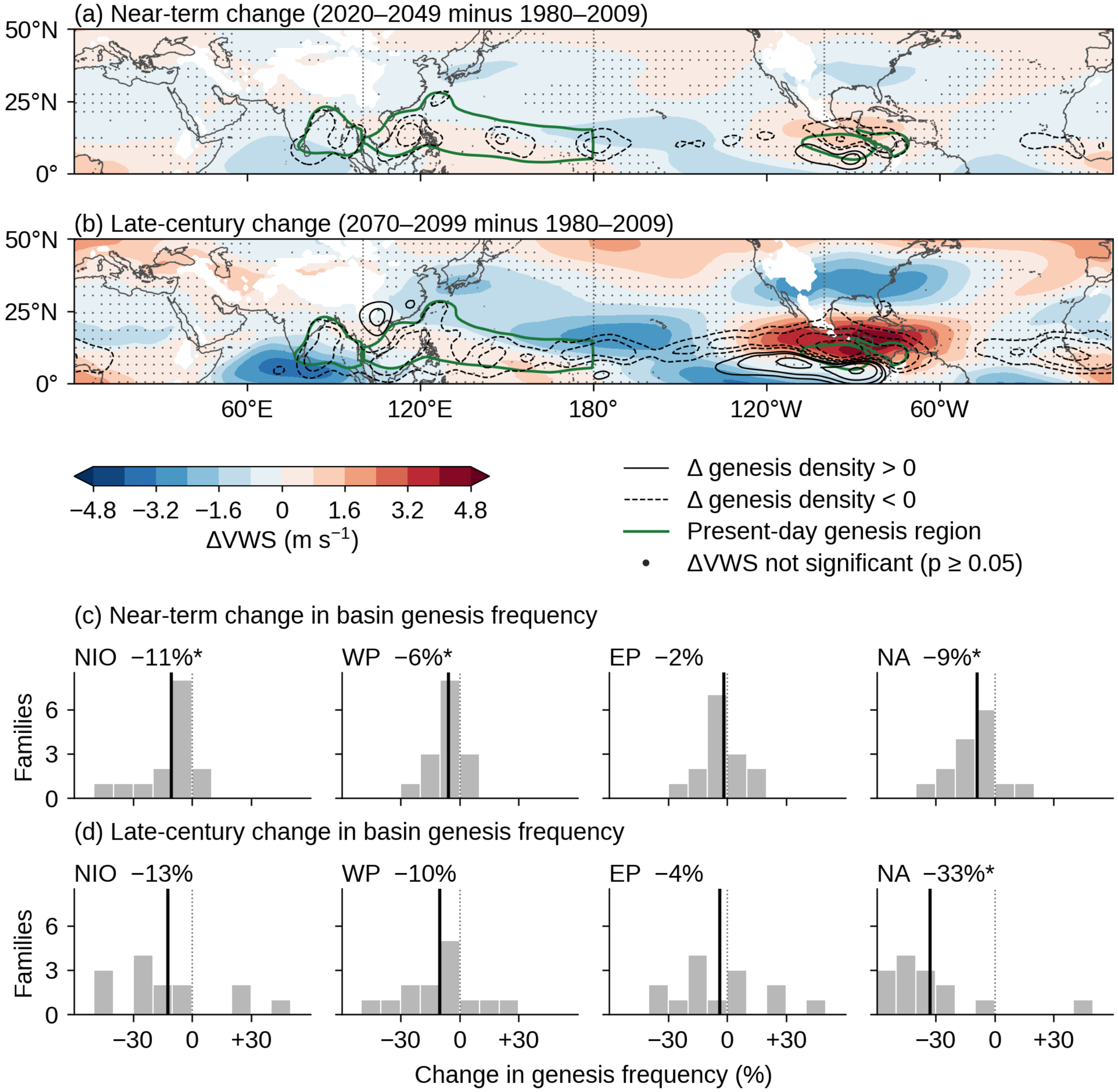

Fig. 3. Projected changes in VWS and TC genesis relative to 1980–2009. (a),(b) Multifamily mean change in total 200–850-hPa VWS (shading) and in genesis density (contours at ±0.02, 0.04, 0.08, and 0.16 $yr^{-1}$ per 5° × 5°; negative dashed) for (a) the near term (2020–2049; 15 families) and (b) the late century (2070–2099; 13 families for VWS and 14 for genesis). Dots mark changes not significant $p < 0.05$ with t test across families. Green contours enclose the present-day genesis region, where density exceeds 50% of each basin's peak, and dotted lines mark basin boundaries. (c),(d) Percentage change in genesis frequency in the north Indian Ocean (NIO), western North Pacific (WP), eastern North Pacific (EP), and North Atlantic (NA), one value per family. Black lines mark the family mean, and asterisks mark mean changes significant at $p < 0.05$ (paired t test across families).

# 4. Screening Proposed Circulation–Cyclone Relationships

Several physical arguments link the large-scale circulation to TC activity (Section 1). For an emergent relationship, the question is whether models whose present-day circulation differs in a given respect also differ in their projected TC changes. We first examine relationships suggested by previous research (Section 4a) and then screen all 100 combinations of circulation metrics and TC metrics (Section 4b).

## *a. Relationships Proposed in Earlier Work*

Among the ideas in Table 1, ITCZ strength (H1) does not significantly correlate with changes in any TC metrics, but the other three are more promising. First, the tropical expansion, marked by a poleward-moving Hadley-cell edge and weakening subtropical shear, has been proposed to drive the observed poleward migration of TC genesis and LMI (Kossin et al. 2014; Studholme and Gulev 2018; Sharmila and Walsh 2018). Second, because most TCs form within or near the ITCZ, its position may control where and how often TCs form (Merlis et al. 2013). Third, VWS enters genesis indices, and strong VWS suppresses genesis and intensification (Gray 1968; Emanuel and Nolan 2004). We examine the first two here (Fig. 4) and return to shear in section 4b.

Tropical expansion yields no emergent relationship (Figure 4). When each of the 25 configurations is counted as an independent model, the present-day Northern Hemisphere Hadley-cell edge correlates with the near-term change in genesis latitude ($r = -0.43$, $p = 0.03$; Fig. 4a). However, configurations of the same model share most of their code and behave alike, so this correlation likely overstates the evidence. After collapsing those configurations into 15 model families, the correlation weakens to $r = -0.34$ ($p = 0.21$), and it vanishes in the late century ($r = -0.06$; Fig. 4b). Neither the subtropical VWS nor the speed or latitude of the jets relates significantly to the change in LMI latitude ($|r| \leq 0.40$, $p \geq 0.15$).

The ITCZ shows more promise but falls short. Families with a more poleward present-day ITCZ project larger decreases in TC frequency, with consistent correlations in both periods. Specifically, $r = -0.55$ ($p = 0.03$) in the near term, and $r = -0.48$ ($p = 0.09$) in the late century (Figs. 4c,d). This relationship, however, rests largely on NESM3, whose ITCZ lies farthest poleward. Without NESM3, the correlation falls to $-0.36$ ($p = 0.21$) and $-0.25$. At 850 hPa, the ITCZ yields weaker correlations ($r = -0.44$ and $-0.42$, $p \geq 0.10$). Even at face value, the relationship would narrow the projected spread by only 10%. With the current sample size, the ITCZ latitude and Hadley-edge relationships are suggestive at best.

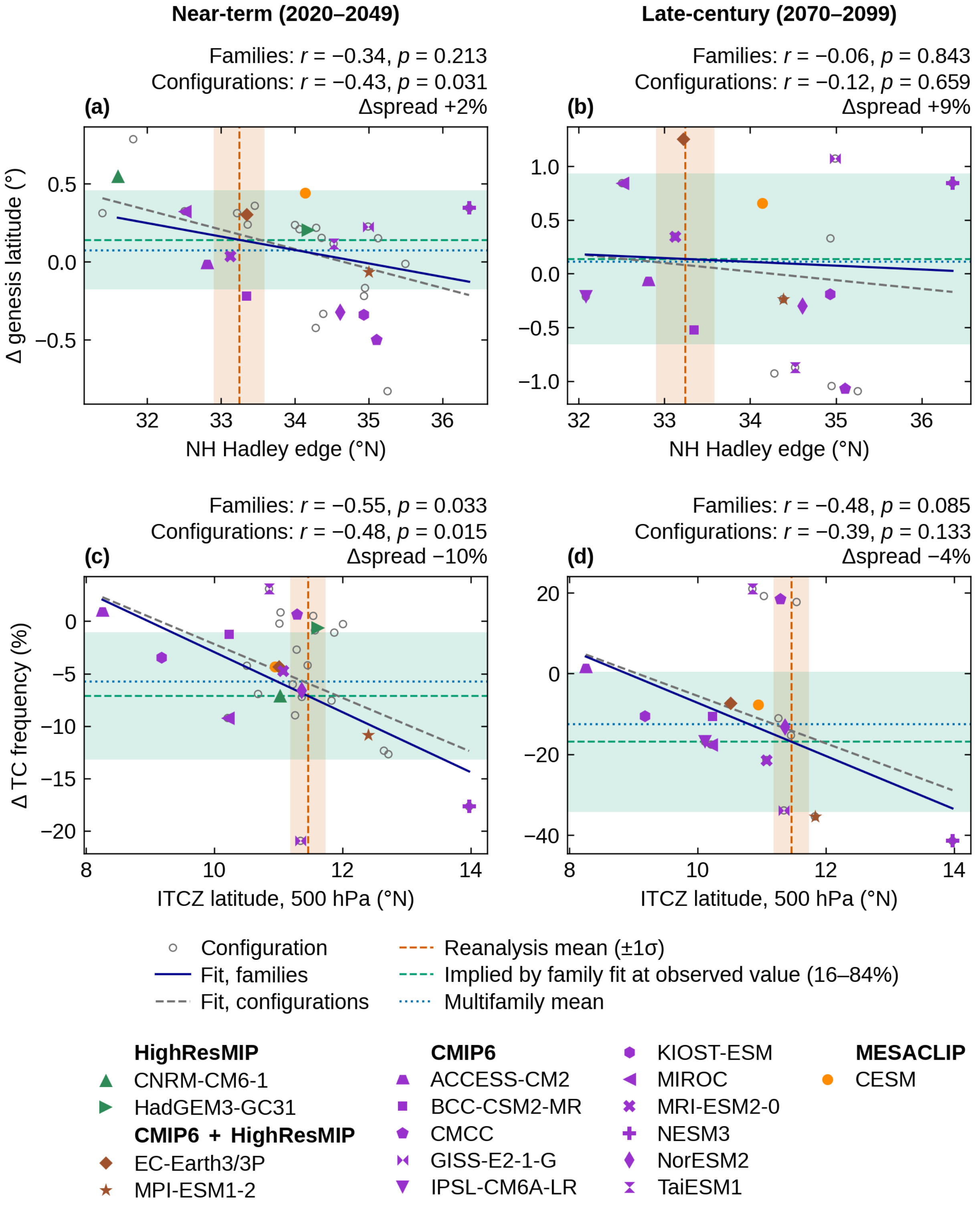

Fig. 4. Two physical relationships from earlier work, tested as emergent constraints. (a),(b) the present-day Northern Hemisphere Hadley-cell edge (zero crossing of the surface zonal wind) against the change in genesis

latitude, and (c),(d) the present-day ITCZ latitude (zero crossing of the 500-hPa streamfunction) against the change in TC frequency, for (left) the near term and (right) the late century. Filled markers are model families and open circles are individual configurations. Solid and dashed lines are least squares fits across families and across configurations, respectively. Orange vertical dashed line and shading mark the reanalysis mean $\pm 1\sigma$. The reanalysis mean is the 1980–2009 mean of ERA5, JRA-3Q, and MERRA-2, and $\sigma$ combines the spread among the reanalyses with internal variability estimated from the spread among the 10 MESACLIP ensemble members. Blue horizontal dotted line shows multi-model mean, green horizontal dashed line and green shading show the range implied by the family fit at the observed value. The median and 16th–84th percentiles of the distribution (green shading) is obtained by combining the prediction error of the fit with the observational uncertainty (Cox et al. 2018). Above each panel are the correlations, p values, and the change in spread of the implied range relative to the intermodel standard deviation.

### *b. Multiple Testing and Model Dependence*

The 25 circulation metrics and 4 TC metrics define 100 candidate relationships (Fig. 5). If none of them were real, about 5 of 100 would reach $p < 0.05$ by chance. We therefore control the false discovery rate, namely the expected proportion of spurious relationships among those we retain, at 10% (Benjamini and Hochberg 1995). Ranking the p values, the procedure retains every relationship up to the largest rank k with p value $\leq 0.10 \times k/100$. With 15 families, a single correlation needs $|r| > 0.51$ to reach $p < 0.05$, whereas a single relationship survives the correction only if $p \leq 0.001$ ($r \approx 0.76$).

In the near term, 16 relationships reach $p < 0.05$ (Fig. 5a). Changes in genesis and LMI latitude correlate with the strength and edge of the Southern Hemisphere Hadley cell ($|r|$ = 0.57–0.61) and with near-equatorial (0°–10°N) VWS ($r = -0.57$ and $-0.54$). The change in LMI latitude also correlates with the 850-hPa ITCZ, the latitude of the northern overturning maximum, and VWS at 10°–20°N ($|r|$ = 0.53–0.56). The change in TC frequency correlates with the ITCZ latitude ($r = -0.55$), the latitude of the northern overturning maximum ($r = -0.56$), the 500-hPa northern Hadley-cell edge ($r = -0.52$), near-equatorial VWS ($r = 0.52$), and VWS ($r=0.79$ at 10°–20°N). After the correction for spurious detection, the only remaining relationship is present-day tropical VWS (10° –20°N) and the change in TC frequency at 10°–20°N ($r = 0.78$). After the false discovery correction, only the relationship between present-day 10°–20°N VWS and the change in TC frequency remains ($q = 0.054$). In the late century, only 2 of the 16 relationships remain nominally significant, and tropical VWS (10° –20°N) again survives ($r = 0.81$, $q = 0.048$; Fig. 5b).

Such persistence argues against a chance correlation driven by internal variability in the projected changes.

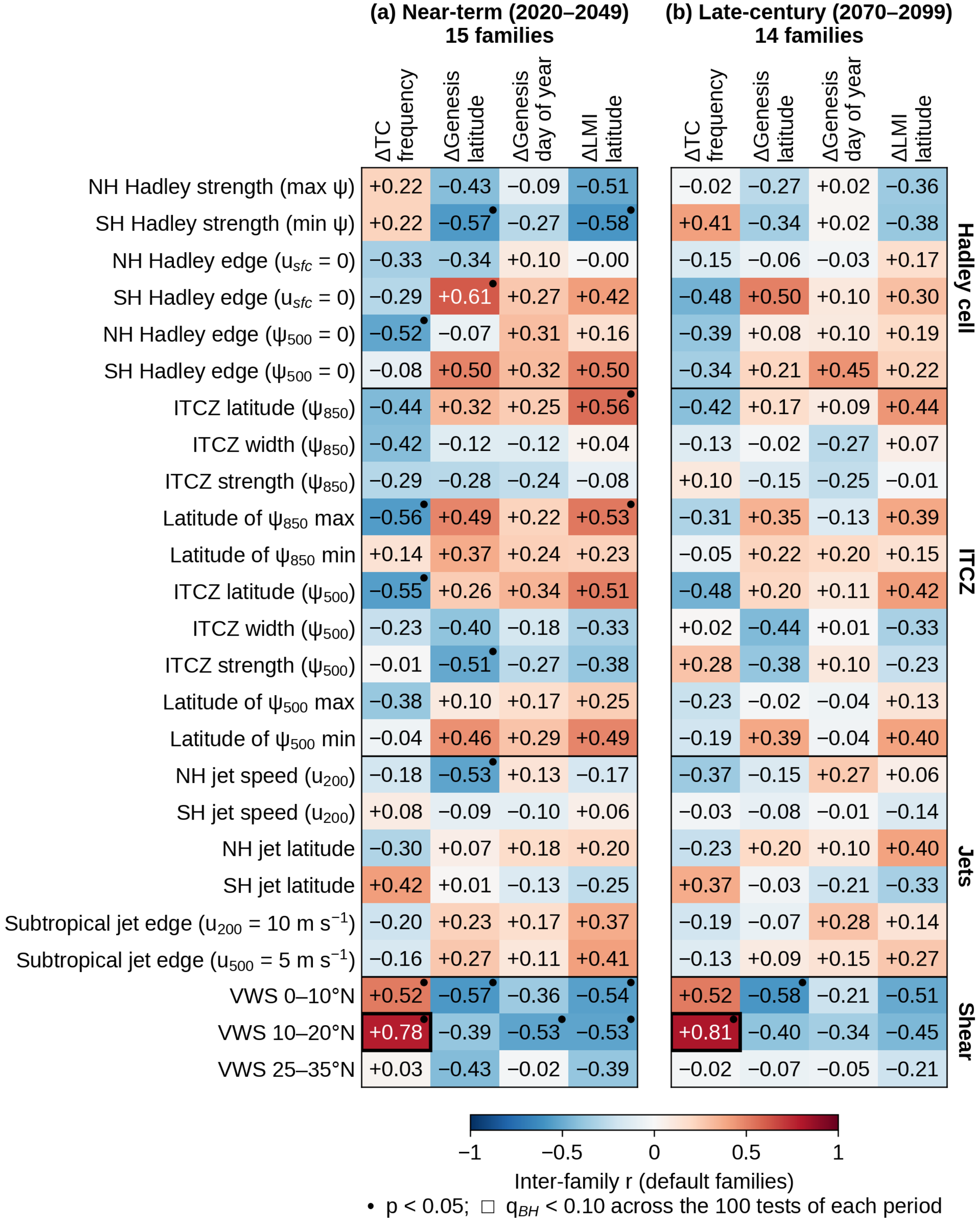

| | | (a) Near-term (2020–2049) 15 families | | | | (b) Late-century (2070–2099) 14 families | | | |
|---|---|---|---|---|---|---|---|---|---|
| | | ΔTC frequency | ΔGenesis latitude | ΔGenesis day of year | ΔLMI latitude | ΔTC frequency | ΔGenesis latitude | ΔGenesis day of year | ΔLMI latitude |
| Hadley cell | NH Hadley strength (max $\psi$) | +0.22 | −0.43 | −0.09 | −0.51 | −0.02 | −0.27 | +0.02 | −0.36 |
| | SH Hadley strength (min $\psi$) | +0.22 | −0.57 • | −0.27 | −0.58 • | +0.41 | −0.34 | +0.02 | −0.38 |
| | NH Hadley edge ($u_{sfc} = 0$) | −0.33 | −0.34 | +0.10 | −0.00 | −0.15 | −0.06 | −0.03 | +0.17 |
| | SH Hadley edge ($u_{sfc} = 0$) | −0.29 | +0.61 • | +0.27 | +0.42 | −0.48 | +0.50 | +0.10 | +0.30 |
| | NH Hadley edge ($\psi_{500} = 0$) | −0.52 • | −0.07 | +0.31 | +0.16 | −0.39 | +0.08 | +0.10 | +0.19 |
| | SH Hadley edge ($\psi_{500} = 0$) | −0.08 | +0.50 | +0.32 | +0.50 | −0.34 | +0.21 | +0.45 | +0.22 |
| ITCZ | ITCZ latitude ($\psi_{850}$) | −0.44 | +0.32 | +0.25 | +0.56 • | −0.42 | +0.17 | +0.09 | +0.44 |
| | ITCZ width ($\psi_{850}$) | −0.42 | −0.12 | −0.12 | +0.04 | −0.13 | −0.02 | −0.27 | +0.07 |
| | ITCZ strength ($\psi_{850}$) | −0.29 | −0.28 | −0.24 | −0.08 | +0.10 | −0.15 | −0.25 | −0.01 |
| | Latitude of $\psi_{850}$ max | −0.56 • | +0.49 | +0.22 | +0.53 • | −0.31 | +0.35 | −0.13 | +0.39 |
| | Latitude of $\psi_{850}$ min | +0.14 | +0.37 | +0.24 | +0.23 | −0.05 | +0.22 | +0.20 | +0.15 |
| | ITCZ latitude ($\psi_{500}$) | −0.55 • | +0.26 | +0.34 | +0.51 | −0.48 | +0.20 | +0.11 | +0.42 |
| | ITCZ width ($\psi_{500}$) | −0.23 | −0.40 | −0.18 | −0.33 | +0.02 | −0.44 | +0.01 | −0.33 |
| | ITCZ strength ($\psi_{500}$) | −0.01 | −0.51 • | −0.27 | −0.38 | +0.28 | −0.38 | +0.10 | −0.23 |
| | Latitude of $\psi_{500}$ max | −0.38 | +0.10 | +0.17 | +0.25 | −0.23 | −0.02 | −0.04 | +0.13 |
| | Latitude of $\psi_{500}$ min | −0.04 | +0.46 | +0.29 | +0.49 | −0.19 | +0.39 | −0.04 | +0.40 |
| Jets | NH jet speed ($u_{200}$) | −0.18 | −0.53 • | +0.13 | −0.17 | −0.37 | −0.15 | +0.27 | +0.06 |
| | SH jet speed ($u_{200}$) | +0.08 | −0.09 | −0.10 | +0.06 | −0.03 | −0.08 | −0.01 | −0.14 |
| | NH jet latitude | −0.30 | +0.07 | +0.18 | +0.20 | −0.23 | +0.20 | +0.10 | +0.40 |
| | SH jet latitude | +0.42 | +0.01 | −0.13 | −0.25 | +0.37 | −0.03 | −0.21 | −0.33 |
| | Subtropical jet edge ($u_{200} = 10$ m $s^{-1}$) | −0.20 | +0.23 | +0.17 | +0.37 | −0.19 | −0.07 | +0.28 | +0.14 |
| | Subtropical jet edge ($u_{500} = 5$ m $s^{-1}$) | −0.16 | +0.27 | +0.11 | +0.41 | −0.13 | +0.09 | +0.15 | +0.27 |
| Shear | VWS 0–10°N | +0.52 • | −0.57 • | −0.36 | −0.54 • | +0.52 | −0.58 • | −0.21 | −0.51 |
| | VWS 10–20°N | +0.78 • □ | −0.39 | −0.53 • | −0.53 • | +0.81 • □ | −0.40 | −0.34 | −0.45 |
| | VWS 25–35°N | +0.03 | −0.43 | −0.02 | −0.39 | −0.02 | −0.07 | −0.05 | −0.21 |

Fig. 5. Correlations across model families between present-day (1980–2009) May–November circulation metrics (rows) and projected changes in Northern Hemisphere TC frequency (fractional change), mean genesis latitude, mean genesis day of year, and mean LMI latitude (columns). The circulation metrics are defined in Table 3 and grouped into Hadley cell, ITCZ, jet, and VWS metrics. (a) the near term (2020–2049; 15 families) and (b) the late century (2070–2099; 14 families). Shading and numbers give the correlation coefficient. Each family value is a two-stage mean (members averaged to configurations and configurations to families) over the runs that provide both the metric and the TC change. Dots mark correlations with $p < 0.05$ (two-sided t test), and black boxes mark those retained when the false discovery rate across the 100 metric–TC pairs of each period is controlled at 10% (Benjamini–Hochberg procedure, $q < 0.10$; Section 2d).

Model dependence also changes which relationships survive. Counted as independent models, the 25 configurations give 17 nominal relationships and 5 survivors (Table S1), including tropical VWS relationship discussed earlier. However, only tropical VWS survives across families and in the late century under every family grouping. The VWS correlations in the near-term hardly change with the grouping, with $r = 0.73$ across configurations and 0.78 across families, though the effective sample size and the p values change. Model dependence thus inflates the confidence in relationships that do not hold up once related models are grouped.

Of the four hypotheses in Table 1, only H4 yields a surviving relationship, and only for VWS between 10° and 20°N, where many TCs develop. Model families with stronger present-day shear project smaller decreases in TC frequency. Section 5 further examines this relationship and how much it narrows the projection uncertainty.

# 5. A Constraint from Tropical Wind Shear

## *a. Relationship and Constrained Projections*

Present-day VWS between 10° and 20°N is the only circulation property whose relationship with projected TC frequency survives the screen, and its observed value narrows the projection by about a third (Fig. 6). Families with stronger VWS project smaller decreases in TC frequency, and the relationship holds its strength as the forced response grows ($r = 0.78$ in the near term and 0.81 in the late century). The observed shear ($11.1 \pm 0.2$ m $s^{-1}$) lies near the middle of the model range, at the 40th and 36th percentiles of the families. Therefore, the constraint narrows the projection more than it shifts the projection. In the near term, the constrained change in TC frequency is −6.3% (−10.8% to −1.8% for 16th–84th percentiles), compared with an unconstrained

−5.7% ± 6.5%. This corresponds to a 33% reduction in spread. In the late century it is −15.4% (−27.1% to −3.7%), compared with −12.5% ± 18.1%, which is a 36% reduction. Three model families project more TCs in each period, both 84th percentiles lie below zero. The 5th–95th percentile ranges (−13.8% to +1.1% and −34.7% to +3.9%) include zero. The strict family grouping gives similar ranges for 16th–84th percentiles: −6.2% (−10.9% to −1.4%) and −17.3% (−24.4% to −10.1%). The range also depends on the TC detection algorithm (Section 5b).

The relationship is not dominated by a single basin. In the near term, the global zonal-mean shear (10°–20°N) correlates positively with the projected frequency change in the north Indian Ocean ($r = 0.74$), the Northwestern Pacific ($r = 0.67$), and the Northeastern Pacific ($r = 0.75$). In the late century, the correlations with these basins are 0.54, 0.81, and 0.83, respectively (Fig. S1). However, it does not correlate significantly with the change in the North Atlantic ($r = 0.24$ and 0.35, $p \geq 0.2$). Interestingly, Figure S1 suggests that shear averaged over each basin's own longitudes is a weaker predictor of every basin’s TC frequency change. The constraint therefore does not simply reflect local suppression of genesis by shear.

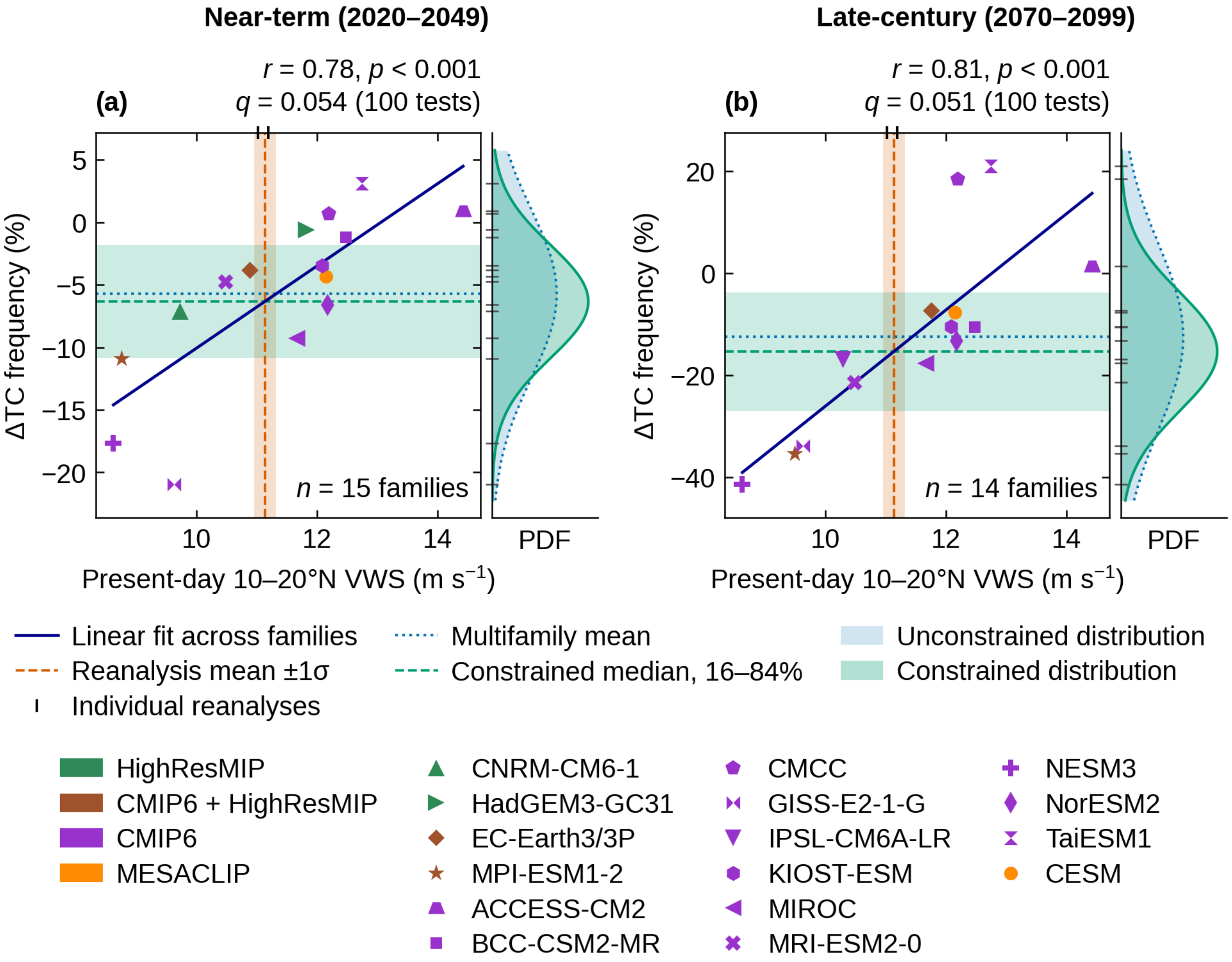

Fig. 6. Emergent relationship between present-day tropical shear and the projected change in Northern Hemisphere TC frequency for (a) the near term (2020–2049; 15 families) and (b) the late century (2070–2099; 14 families). Markers show, for each model family, the May–November 1980–2009 VWS averaged over 10°–20°N and the projected fractional change in May–November TC frequency relative to 1980–2009. Marker color indicates the archives the family draws on, and the solid line is the least squares fit. The orange line and shading mark the observed shear: the mean of ERA5, JRA-3Q, and MERRA-2 ±1σ, where σ combines the spread among the reanalyses with internal variability estimated from the MESACLIP ensemble; ticks on the upper axis mark the individual reanalyses. The dashed green line and green shading show the median and 16th–84th percentiles of the constrained change, obtained by combining the prediction error of the fit with the observational uncertainty (Cox et al. 2018), and the dotted blue line marks the multifamily mean. Side panels compare the unconstrained distribution (normal, with the multifamily mean and sample standard deviation; blue) with the constrained distribution (green); ticks mark the family values. Above each panel are the correlation, its p value, and its q value in the screen of 100 relationships.

## *b. Robustness*

The relationship passes five of the six robustness tests (Table 4). Omitting any family in turn leaves r between 0.72 and 0.81 ($p \le 0.004$), so no single family drives the relationship. In a perfect-model test, the constrained 16th–84th percentile range contains the withheld family's change in 80% of cases (vs nominally 68%). The constraint reduces the root-mean-square prediction error by 32% relative to the multifamily mean. The relationship persists into the late century ($r = 0.81$, $q = 0.051$) and is not an artifact of differences in global warming magnitude (see below). It fails only under the strict family grouping in the near term, where the correlation is similar there ($r = 0.74$ across 10 families). But with fewer independent samples, it no longer survives the false discovery correction ($p = 0.015$, $q = 0.33$). Under the same grouping it does survive in the late century ($r = 0.89$, $q = 0.064$).

| Test | Criterion | Default families | Strict families |
| --- | --- | --- | --- |
| (i) Single-family influence | $p < 0.05$ with each family omitted | **Pass:** $r$ = 0.72–0.81; largest $p = 0.004$ | **Pass:** $r$ = 0.70–0.80; largest $p = 0.034$ |
| (ii) Calibration | Coverage consistent with 0.68; skill > 0 | **Pass:** coverage 0.80; skill 0.32 ($n = 15$) | **Pass:** coverage 0.80; skill 0.24 ($n = 10$) |
| (iii) Late-century persistence | Same sign; $q < 0.10$ | **Pass:** $r = 0.81$; $q = 0.051$; leave-one-out $r$ = 0.75–0.85 ($n = 14$) | **Pass:** $r = 0.89$; $q = 0.064$ ($n = 10$) |
| (iv) Warming normalization | Same sign; $p < 0.05$ | **Pass:** *near* $r = 0.74$ ($p = 0.002$), *partial 0.78* ($n = 15$); *late* $r = 0.78$ ($p < 0.001$), *partial 0.81* ($n = 14$) | **Pass:** *near* $r = 0.69$ ($p = 0.026$), *partial 0.74* ($n = 10$); *late* $r = 0.85$ ($p = 0.002$), *partial 0.88* ($n = 10$) |
| (v) Family grouping | $q < 0.10$ | Reference: $r = 0.78$; $q = 0.054$ ($n = 15$) | **Fail:** $r = 0.74$; $p = 0.015$; $q = 0.33$ ($n = 10$) |
| (vi) Tracker (HighResMIP and MESACLIP subset) | Same sign; $p < 0.05$ on the same configurations | **Pass for the subset tested:** $r = 0.77$ ($p = 0.006$) with TempestExtremes vs 0.87 with TRACK (11 configurations, 5 families) | Not testable separately (5 families) |

Table 4. Robustness of the tropical-shear relationship. Section 2d describes the robustness tests of the relationship between present-day 10°–20°N vertical wind shear and the projected change in Northern Hemisphere TC frequency. Results refer to the near-term change (2020–2049) unless stated otherwise; in panel b, near and late denote 2020–2049 and 2070–2099. $n$ is the number of families. The relationship passes the near-term screen only with the default grouping (test v); the strict families column shows how it behaves under the strict grouping regardless.

Dependence on the TC tracker can be tested only for HighResMIP and MESACLIP, where TempestExtremes tracks exist (Ullrich and Zarzycki 2017). Across these 11 configurations (five families), present-day shear correlates with the near-term TC frequency change at $r = 0.87$ with TRACK and $r = 0.77$ with TempestExtremes ($p = 0.006$). TempestExtremes also projects a smaller decline in 9 of the 11 configurations (−2.9% against −5.0%), significant with paired t test ($p = 0.05$). The difference behaves as an offset (slope of ~1.0, intercept of +1.9 percentage points). Consequently, such an offset does not affect the emergent relationship or its narrowing of the spread, but it shifts the constrained value. Applied to all families, it would move the near-term constrained median from −6.3% to about −4.5% and the 84th percentile from −1.8% to about 0%, corresponding to ~40% of the constrained half-range. The finding highlights the projection’s sensitivity to TC tracker, though whether CMIP6 models show a similar offset cannot be determined with the available track data.

Further sensitivity checks support the relationship. First, the relationship is not sensitive to small changes in the latitude band (Fig. S2). Second, including the one run excluded by the storm-count rule (MIROC-ES2L) weakens the correlation slightly ($r \sim 0.77$ in both periods), and the relationship then survives the false discovery correction in the near term ($q = 0.09$) but not in the late century ($q = 0.15$). Third, a permutation test that preserves the family structure gives $p = 0.002$ and 0.001. The relationship is thus robust in sign and magnitude, and significant under most choices.

### *c. What the Shear Predictor Represents*

The VWS-based emergent relationship does not simply reflect differences in global warming (Fig. 7; Table S2). The families warm by 0.9–1.9 K in the near term and 2.8–5.0 K in the late century, but warming explains only 6% and 21% of the intermodel variance of the frequency change (Fig. 7a), and none when the two periods are pooled ($r = -0.07$). Present-day shear is unrelated to warming ($r = 0.12$ and 0.22). Its correlation with the TC frequency change persists when warming is held fixed (partial $r = 0.78$ and 0.81) or the change is expressed per kelvin ($r = 0.74$ and 0.78; Fig. 7b). The observed shear constrains the change to −5.2% $K^{-1}$ (−9.1 to −1.4%) in the near term and −4.5% $K^{-1}$ (−7.8 to −1.3%) in the late century (Fig. 7c). This translates to −10.5% (−18.2 to −2.8%) at 2 K of global warming relative to 1980–2009, and the constraint still narrows the spread.

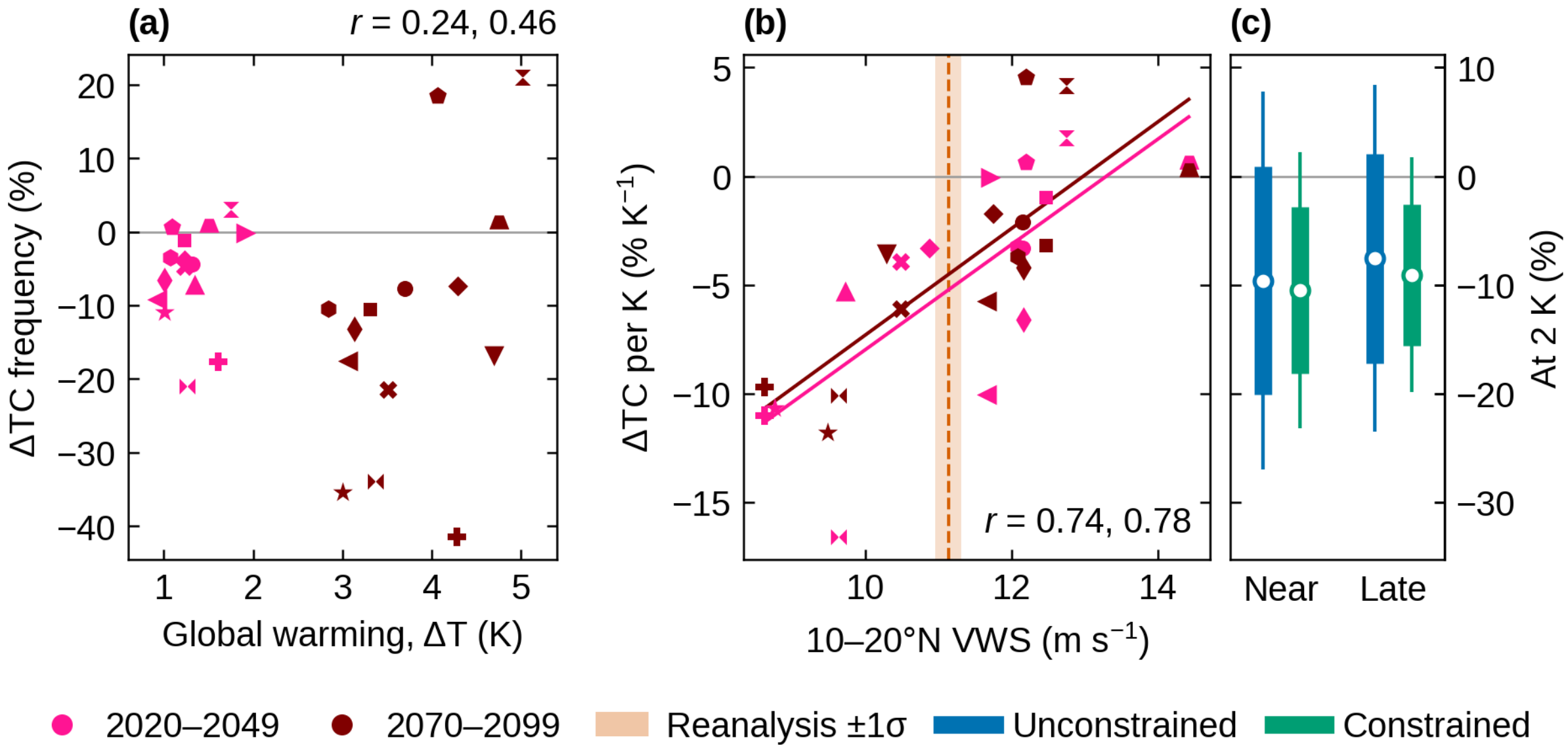

Fig. 7. Global warming and the tropical-shear relationship. (a) Projected change in Northern Hemisphere TC frequency against the change in global-mean near-surface air temperature (ΔT) from 1980–2009, for the near term (2020–2049; pink; 15 families) and the late century (2070–2099; maroon; 14 families). (b) The frequency change per kelvin of ΔT against present-day May–November VWS over 10°–20°N, with least squares fits for each period. The orange line and shading mark the reanalysis mean ±1σ. (c) Unconstrained (blue) and constrained (green) change per kelvin. The panel shows medians (circles), 16th–84th percentiles (thick bars), and 5th–95th percentiles (thin bars). The right axis gives the change at 2 K of global warming. Markers identify families as in Fig. 6, and r is given for the near term and the late century.

The present-day tropical shear is associated with distinct patterns of the coupled SST and the tropical circulation (Fig. 8). Families with stronger 10°–20°N shear have a relatively warm Indian Ocean, western Pacific, and subtropical South Pacific, and a relatively cool northeastern Pacific and North Atlantic (Fig. 8a). The same pattern accompanies the difference in shear between each family's coupled and AMIP simulations (Fig. 8d). Under the default family grouping, the shear therefore largely reflects the models' coupled SST rather than their atmospheric physics. The present-day pattern also resembles that associated with the projected frequency change (Fig. 8g). High-shear families also place the ITCZ farther south ($r = -0.78$), consistent with their cooler northern subtropical oceans and the ITCZ’s tendency of shifting away from a relatively cool hemisphere (Kang et al. 2008; Schneider et al. 2014). Once shear is controlled, ITCZ latitude adds nothing to the prediction of TC frequency (partial $r = 0.15$), whereas shear retains its predictive power once the ITCZ is controlled (partial $r = 0.68$). Shear and the ITCZ’s edge location have similar predictive power and are hard to untangle (Text S3).

These results point to a dependence of the TC response on the present-day tropical mean state. Some model families are relatively warm in the Indian Ocean and Northwestern Pacific, and relatively cool in the northern subtropical Pacific and Atlantic. These model families place the ITCZ farther south, have stronger 10°–20°N shear, and project smaller decreases in TC frequency, mostly in the Pacific and the north Indian Ocean. This SST pattern resembles the pattern that regulates the Atlantic shear (Latif et al. 2007). Under strict family grouping, the SST pattern associated with NH TC frequency changes shows a pattern modulating the zonal gradient of equatorial Pacific, though the field significance is much lower ($p=0.18$; Figure S4).

Like the boreal summer Hadley circulation (Hoskins et al. 2020), the zonal mean integrates regional circulations. Over the north Indian Ocean and western North Pacific, high-shear families have larger local shear decreases ($r = -0.47$ in the near term), but these explain only part of the basin TC changes ($|r| \leq 0.42$). In comparison, present-day zonal-mean shear predicts the basin TC changes at $r = 0.67–0.75$. Furthermore, none of the basin distribution of genesis or regional relative SST, or regions shear change fully accounts for the relationship between present-day shear and TC frequency changes (Text S3). The majority of the intermodel spread of zonal-mean shear and its covariance with the TC frequency change does come from the eastern Pacific and Atlantic sectors (180°–0°). The relatively cool northeastern Pacific and North Atlantic also correspond to high shear and weaker ascending motion north of the regional ITCZ (Fig. 8).

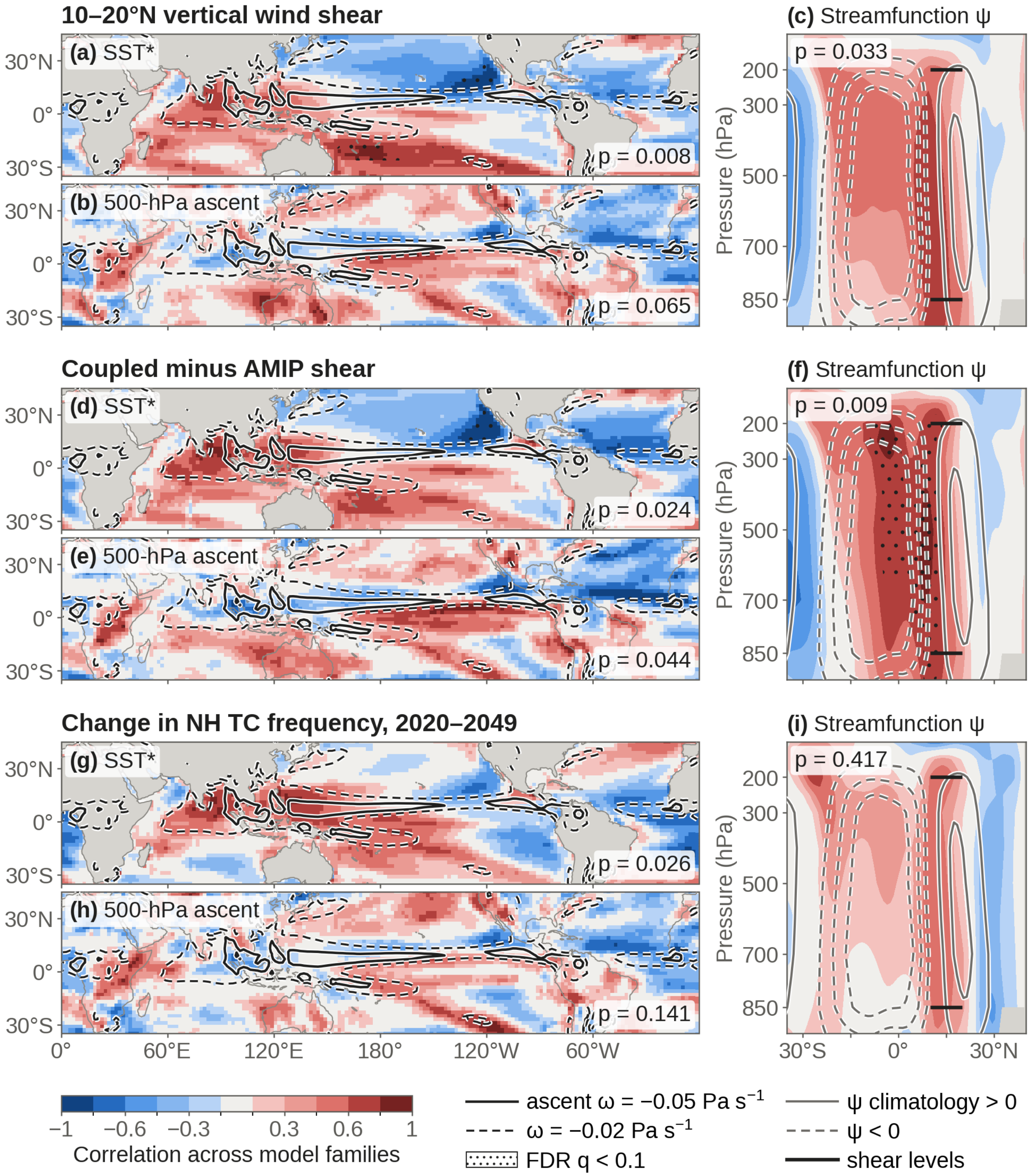

Fig. 8. Present-day climate states associated with the tropical-shear relationship: correlation across model families between May–November 1980–2009 fields and (a)–(c) present-day VWS over 10°–20°N (15 families), (d)–(f) the difference in that shear between each family's coupled and atmosphere-only (AMIP) simulations (13 families), and (g)–(i) the projected near-term (2020–2049) change in Northern Hemisphere TC frequency (14 families. (a)–(c) exclude CESM1.3-HR due to the lack of corresponding AMIP simulations. Each row shows

relative SST (SST minus its 30°S–30°N mean), 500-hPa ascent $-\omega$ (smoothed with a 2° Gaussian), and the zonal-mean meridional mass streamfunction $\psi$. Red indicates warmer relative SST, stronger ascent, or larger $\psi$ where the row variable is larger. The p value in each panel is the field significance: the fraction of 2000 permutations of the family values that yield at least as large an area (maps, 35°S–45°N) or mass ($\psi$, 35°S–40°N, 925–100 hPa) of locally significant correlation ($p < 0.05$). Dots mark points significant when the false discovery rate is controlled at 10%. Black map contours show the multifamily mean ascent ($\omega = -0.05$ Pa $s^{-1}$, solid; $-0.02$ Pa $s^{-1}$, dashed). Gray contours in the $\psi$ panels show the multifamily mean $\psi$ ($-12$, $-8$, and $-4 \times 10^{10}$ kg $s^{-1}$, dashed, the cross-equatorial cell; 2 and $4 \times 10^{10}$ kg $s^{-1}$, solid). Gray shading marks levels below ground over more than 20% of the latitude circle, and black bars mark the 200- and 850-hPa levels at 10°–20°N where the shear is defined.

## 6. Summary and Discussion

Relationships between the large-scale circulation and TC activity underpin many hypotheses about how TCs will respond to warming. We tested whether these relationships act as emergent constraints in efforts to narrow the projections using observations of present-day circulation. We screened 100 relationships between 25 circulation metrics and projected changes in four TC metrics across 16 families of CMIP6, HighResMIP, and MESACLIP simulations. The analyses explicitly account for model dependence and false discovery.

Few of the proposed relationships (Table 1) appear as emergent relationships in these models. In the near term, 16 of the 100 relationships are nominally significant, an excess over the number expected by chance. However, only one survives control of the false discovery, and most of the others do not persist into the late century. The Hadley-cell edge (H3) is related to the projected shift in genesis latitude only when closely related configurations are treated as independent. The ITCZ latitude (H2) relates to TC frequency largely through one model family and adds no information once tropical shear is known. With 15 families, only strong relationships ($|r| \gtrsim 0.76$) can survive the false discovery correction, so weaker ones may exist but stay undetected.

The surviving relationship links present-day 10°–20°N shear to the projected change in TC frequency. Families with stronger shear project smaller decreases ($r = 0.78$ in the near term and 0.81 in the late century). The relationship withstands the omission of any single model family, a perfect-model test, and normalization by global warming. It also stands in a search over alternative latitude bands and longitude sectors. The constrained change in Northern Hemisphere TC frequency is −6.3% (−10.8% to −1.8% for 16th–84th percentiles) for 2020–2049 and −15.4% (−27.1% to −3.7%) for 2070–2099. Both ranges are about one-third narrower than the unconstrained ones. Per kelvin of global warming, it constrains the change to −5.2% $K^{-1}$ in the near term and −4.5% $K^{-1}$ in the late century. However, under a stricter grouping of atmospheric model lineage, the near-term relationship is similar ($r=0.74$) does not survive the false discovery correction ($q = 0.33$). The constrained value also depends on the tracking algorithm, and the sensitivity is large enough to change whether a near-term change of zero resides within the constrained range.

The surviving relationship supports the shear predictor of H4 but not its proposed pathway. Neither the projected shear change, nor the ITCZ shift (H2) or zonal-mean mid-tropospheric drying (H1) mediates the frequency change (Section 5c; Text S3). Instead, the projected change varies with the present-day tropical mean state, of which shear is one expression (section 5c). Families with stronger shear have a relatively warm Indian Ocean and western Pacific, a relatively cool northeastern Pacific and North Atlantic, and an ITCZ displaced southward. Models with a common atmosphere share this state (not shown). The relationship thus appears to act through how strongly TCs respond rather than how much the environment changes. Whether the mean state or shared atmospheric physics sets that response remains open.

This SST pattern differs from the discrepancy between simulated and observed tropical Pacific SST trends that could bias regional TC projections (Sobel et al. 2023; Zhao and Knutson 2024). That discrepancy is likely an error shared by nearly all models (Simpson et al. 2025 and references therein), which shifts the ensemble as a whole and lies beyond the reach of any emergent constraint. In comparison, the pattern documented here describes present-day differences among models, chiefly between the Indo-Pacific and the Atlantic, and is largely unrelated to the zonal SST gradient of the equatorial Pacific, the common SST bias (Hsu et al. 2019), or tropical-mean SST (Li and Xie 2012).

The results presented here motivate several directions for future research. Including data from the CMIP7 and HighResMIP2 (Roberts et al. 2025) ensemble can provide an important test of the validity and robustness of the identified relationships (e.g., about 3 percentage points less decrease per m $s^{-1}$ of present-day 10°–20°N shear). Ideally, more late-century runs and large single-model ensembles (Mizuta et al. 2017) may help better isolate the influence of anthropogenic forcing from internal variability. Furthermore, the present-day shear of kilometer-scale simulations, such as those of Destination Earth (DestinE), may give a prior expectation for their TC response if placed on Fig. 6. A broader more diverse model set would also reduce the risk of overconfidence from interdependent models (Caldwell et al. 2014; Sanderson et al. 2015, 2021) and might allow weaker relationships (e.g., the Hadley cell and ITCZ) to constrain TC projections. Targeted experiments that impose the SST patterns of high- and low-shear families under the same warming would separate the mean-state dependence from shared model physics.

More broadly, the search for emergent constraints on TC projections should be guided by physical reasoning about the sources of intermodel spread rather than the mean response, and candidates should be judged against comprehensive robustness checks. On these terms, present-day tropical shear provides a modest (~33%) but credible narrowing of projected Northern Hemisphere TC frequency. Preliminary checks suggest a similar narrowing for projected Southern Hemisphere TC frequency (not shown). Its connection to the coupled SST state points to where the disagreement among models originates and warrants future study.

## *Acknowledgments*

M.R. and G.Z. are supported by the U.S. National Science Foundation Award AGS-2327959. K.A.R. is supported by the U.S. National Science Foundation Awards AGS-2327958 and AGS-2244917, and the U.S. Department of Energy Office of Science funding under the HyperFORMANCE: A Framework for Optimization, Research, Modeling and Ai with Nonlinear Coupled Energy-Land-Water Systems project. D.F. is supported by the U.S. National Science Foundation Awards AGS-2231237 and AGS-2332469. B.M. acknowledges support by the Regional and Global Model Analysis (RGMA) component of the Earth and Environmental System Modeling Program of the U.S. Department of Energy's Office of Biological & Environmental Research (BER) under Lawrence Livermore National Lab subaward DE-AC52-07NA27344, Lawrence Berkeley National Lab subaward DE-AC02-05CH11231, and Pacific Northwest National Lab subaward DE-AC05-76RL01830. This work was also supported by the National Science Foundation (NSF) National Center for Atmospheric Research (NCAR), which is a major facility sponsored by NSF under Cooperative Agreement No. 1852977. We acknowledge computing support from the Casper system (https://ncar.pub/casper) provided by NSF NCAR. M.R. thanks Drs. Zhuo Wang and Ryan Sriver for their input to the analysis and an early draft. G.Z. thanks Drs. Suzana Camargo and Rei Chemke for insightful discussions and Anthropic for access to Claude.

## *Data Availability Statement*

The IBTrACS dataset (Knapp et al. 2010; Gahtan et al. 2024) is archived by the U.S. National Centers for Environmental Information (www.ncei.noaa.gov/products/international-best-track-archive). TempestExtremes (Ullrich and Zarzycki 2017) and TRACK (Hodges et al. 2017) track data for HighResMIP (Roberts et al. 2020) simulations are openly available at the following URL: http://catalogue.ceda.ac.uk/uuid/e82a62d926d7448696a2b60c1925f811. The TRACK data of the CMIP6, MESACLIP, and JRA-3Q TRACK were provided by K.I.H. The track data are available from K.I.H. on request. TC values derived from TRACK data are archived at a Zenodo repository.

ERA5, MERRA-2, and JRA-3Q circulation data (Hersbach et al. 2020) are accessible via the NSF NCAR Research Data Archive (RDA) at the following URL/DOI: https://doi.org/10.5065/BH6N-5N20. CMIP6 (Eyring et al. 2016) and HighResMIP (Haarsma et al. 2016) circulation data are hosted by the Earth System Grid Federation (ESGF) and can be accessed at the following URL: https://esgf-node.ornl.gov/search/.

Model output is cited individually as follows: CMIP6 historical and SSP5-8.5 simulations (Boucher et al. 2018, 2019; NASA/GISS 2018, 2020; Tatebe and Watanabe 2018; Voldoire 2018, 2019a–c; Wu et al. 2018; Bentsen et al. 2019a,b; Cao 2019; Cao and Wang 2019; Dix et al. 2019a,b; EC-Earth Consortium 2019a,c; Jungclaus et al. 2019; Kim et al. 2019a,b; Ridley et al. 2019a,b; Schupfner et al. 2019; Seland et al. 2019a,b; Shiogama et al. 2019; Wieners et al. 2019a,b; Xin et al. 2019; Yukimoto et al. 2019a,b; Good 2020; Jackson 2020; Lee and Liang 2020a,b; Lovato and Peano 2020a,b; Lovato et al. 2021a,b) and HighResMIP simulations (Roberts 2017, 2018; von Storch et al. 2017; EC-Earth Consortium 2018, 2019b). MESACLIP (Castruccio et al. 2024a,b) circulation data can be accessed via the NSF NCAR GDEX at the following URLs/DOIs: https://doi.org/10.5065/7N1X-K278 (historical) and https://doi.org/10.5065/PNCR-5S34 (RCP8.5).

*AI Use Statement.*

The code workflow and infrastructure for data processing, analysis, and figure generation were first developed by authors and then refined using Claude Opus. Claude AI was also used to assist manuscript drafting, including fact checking, grammar, and editing. All AI output was verified by authors.

# REFERENCES

Abramowitz, G., and Coauthors, 2019: ESD Reviews: Model dependence in multi-model climate ensembles: Weighting, sub-selection and out-of-sample testing. *Earth System Dynamics*, **10**, 91–105, https://doi.org/10.5194/esd-10-91-2019.

Adam, O., and Coauthors, 2018: The TropD software package (v1): Standardized methods for calculating tropical-width diagnostics. *Geoscientific Model Development*, **11**, 4339–4357, https://doi.org/10.5194/gmd-11-4339-2018.

Anjana, U., and K. K. Kumar, 2023: New insights into the poleward migration of tropical cyclones and its association with Hadley circulation. *Scientific Reports*, **13**, 15009, https://doi.org/10.1038/s41598-023-42323-7.

Ballinger, A. P., T. M. Merlis, I. M. Held, and M. Zhao, 2015: The sensitivity of tropical cyclone activity to off-equatorial thermal forcing in aquaplanet simulations. *Journal of the Atmospheric Sciences*, **72**, 2286–2302, https://doi.org/10.1175/JAS-D-14-0284.1.

Barnes, E. A., and L. Polvani, 2013: Response of the midlatitude jets, and of their variability, to increased greenhouse gases in the CMIP5 models. *Journal of Climate*, **26**, 7117–7135, https://doi.org/10.1175/JCLI-D-12-00536.1.

Bell, R., J. Strachan, P. L. Vidale, K. Hodges, and M. Roberts, 2013: Response of tropical cyclones to idealized climate change experiments in a global high-resolution coupled general circulation model. *Journal of Climate*, **26**, 7966–7980, https://doi.org/10.1175/JCLI-D-12-00749.1.

Benjamini, Y., and Y. Hochberg, 1995: Controlling the false discovery rate: A practical and powerful approach to multiple testing. *Journal of the Royal Statistical Society: Series B*, **57**, 289–300, https://doi.org/10.1111/j.2517-6161.1995.tb02031.x.

Bentsen, M., and Coauthors, 2019a: NCC NorESM2-MM model output prepared for CMIP6 ScenarioMIP ssp585. Earth System Grid Federation, accessed 2 November 2026, https://doi.org/10.22033/ESGF/CMIP6.8321.

——, and Coauthors, 2019b: NCC NorESM2-MM model output prepared for CMIP6 CMIP historical. Earth System Grid Federation, accessed 2 November 2026, https://doi.org/10.22033/ESGF/CMIP6.8040.

Boé, J., A. Hall, and X. Qu, 2009: September sea-ice cover in the Arctic Ocean projected to vanish by 2100. *Nature Geoscience*, **2**, 341–343, https://doi.org/10.1038/ngeo467.

Borodina, A., E. M. Fischer, and R. Knutti, 2017: Models are likely to underestimate increase in heavy rainfall in the extratropical regions with high rainfall intensity. *Geophysical Research Letters*, **44**, 7401–7409, https://doi.org/10.1002/2017GL074530.

Boucher, O., and Coauthors, 2018: IPSL IPSL-CM6A-LR model output prepared for CMIP6 CMIP historical. Earth System Grid Federation, accessed 2 November 2026, https://doi.org/10.22033/ESGF/CMIP6.5195.

——, and Coauthors, 2019: IPSL IPSL-CM6A-LR model output prepared for CMIP6 ScenarioMIP ssp585. Earth System Grid Federation, accessed 2 November 2026, https://doi.org/10.22033/ESGF/CMIP6.5271.

Bourdin, S., S. Fromang, W. Dulac, J. Cattiaux, and F. Chauvin, 2022: Intercomparison of four algorithms for detecting tropical cyclones using ERA5. *Geoscientific Model Development*, **15**, 6759–6786, https://doi.org/10.5194/gmd-15-6759-2022.

Bowman, K. W., N. Cressie, X. Qu, and A. Hall, 2018: A hierarchical statistical framework for emergent constraints: Application to snow-albedo feedback. *Geophysical Research Letters*, **45**, 1382–1390, https://doi.org/10.1029/2018GL080082.

Brient, F., 2020: Reducing uncertainties in climate projections with emergent constraints: Concepts, examples and prospects. *Advances in Atmospheric Sciences*, **37**, 1–15, https://doi.org/10.1007/s00376-019-9140-8.

Burnett, A. C., A. Sheshadri, L. G. Silvers, and T. Robinson, 2021: Tropical cyclone frequency under varying SSTs in aquaplanet simulations. *Geophysical Research Letters*, **48**, e2020GL091980, https://doi.org/10.1029/2020GL091980.

Byrne, M. P., and T. Schneider, 2016: Narrowing of the ITCZ in a warming climate: Physical mechanisms. *Geophysical Research Letters*, **43**, 11350–11357, https://doi.org/10.1002/2016GL070396.

——, A. G. Pendergrass, A. D. Rapp, and K. R. Wodzicki, 2018: Response of the intertropical convergence zone to climate change: Location, width, and strength. *Current Climate Change Reports*, **4**, 355–370, https://doi.org/10.1007/s40641-018-0110-5.

Caldwell, P. M., C. S. Bretherton, M. D. Zelinka, S. A. Klein, B. D. Santer, and B. M. Sanderson, 2014: Statistical significance of climate sensitivity predictors obtained by data mining. *Geophysical Research Letters*, **41**, 1803–1808, https://doi.org/10.1002/2014GL059205.

——, M. D. Zelinka, and S. A. Klein, 2018: Evaluating emergent constraints on equilibrium climate sensitivity. *Journal of Climate*, **31**, 3921–3942, https://doi.org/10.1175/JCLI-D-17-0631.1.

Camargo, S. J., and A. A. Wing, 2016: Tropical cyclones in climate models. *Wiley Interdisciplinary Reviews: Climate Change*, **7**, 211–237, https://doi.org/10.1002/wcc.373.

——, and Coauthors, 2020: Characteristics of model tropical cyclone climatology and the large-scale environment. *Journal of Climate*, **33**, 4463–4487, https://doi.org/10.1175/JCLI-D-19-0500.1.

——, M. K. Tippett, A. H. Sobel, C.-Y. Lee, B. Fosu, and K. I. Hodges, 2025: Tropical cyclones and associated environmental fields in CMIP6 models. *Journal of Climate*, **38**, 3877–3902, https://doi.org/10.1175/JCLI-D-24-0629.1.

Cao, J., 2019: NUIST NESMv3 model output prepared for CMIP6 ScenarioMIP ssp585. Earth System Grid Federation, accessed 2 November 2026, https://doi.org/10.22033/ESGF/CMIP6.8790.

——, and B. Wang, 2019: NUIST NESMv3 model output prepared for CMIP6 CMIP historical. Earth System Grid Federation, accessed 2 November 2026, https://doi.org/10.22033/ESGF/CMIP6.8769.

Castruccio, F., P. Chang, G. Danabasoglu, D. Fu, N. Rosenbloom, Q. Zhang, T. King, and X. Liu, 2024a: MESACLIP: A 10-member ensemble of CESM HR historical (1920–2005) simulations. NSF National Center for Atmospheric Research, https://doi.org/10.5065/7N1X-K278.

——, ——, ——, ——, ——, ——, ——, and ——, 2024b: MESACLIP: A 10-member ensemble of CESM HR RCP 8.5 (2006–2100) simulations. NSF National Center for Atmospheric Research, https://doi.org/10.5065/PNCR-5S34.

Chand, S. S., and Coauthors, 2022: Declining tropical cyclone frequency under global warming. *Nature Climate Change*, **12**, 655–661, https://doi.org/10.1038/s41558-022-01388-4.

Chang, P., and Coauthors, 2020: An unprecedented set of high-resolution Earth system simulations for understanding multiscale interactions in climate variability and change. *Journal of Advances in Modeling Earth Systems*, **12**, e2020MS002298, https://doi.org/10.1029/2020MS002298.

——, and Coauthors, 2026: Future extreme precipitation amplified by intensified mesoscale moisture convergence. *Nature Geoscience*, **19**, 33–41, https://doi.org/10.1038/s41561-025-01859-1.

Chavas, D. R., and K. A. Reed, 2019: Dynamical aquaplanet experiments with uniform thermal forcing: System dynamics and implications for tropical cyclone genesis and size. *Journal of the Atmospheric Sciences*, **76**, 2257–2274, https://doi.org/10.1175/JAS-D-19-0001.1.

Chemke, R., and J. Yuval, 2023: Human-induced weakening of the Northern Hemisphere tropical circulation. *Nature*, **617**, 529–532, https://doi.org/10.1038/s41586-023-05903-1.

——, and ——, 2026: Climate change shifts the North Pacific storm track polewards. *Nature*, **649**, 626–630, https://doi.org/10.1038/s41586-025-09895-y.

Cox, P. M., C. Huntingford, and M. S. Williamson, 2018: Emergent constraint on equilibrium climate sensitivity from global temperature variability. *Nature*, **553**, 319–322, https://doi.org/10.1038/nature25450.

——, M. S. Williamson, P. Friedlingstein, C. D. Jones, N. Raoult, J. Rogelj, and R. M. Varney, 2024: Emergent constraints on carbon budgets as a function of global warming. *Nature Communications*, **15**, 1885, https://doi.org/10.1038/s41467-024-46137-7.

Davis, C. A., 2018: Resolving tropical cyclone intensity in models. *Geophysical Research Letters*, **45**, 2082–2087, https://doi.org/10.1002/2017GL076966.

Davis, N., and T. Birner, 2017: On the discrepancies in tropical belt expansion between reanalyses and climate models and among tropical belt width metrics. *Journal of Climate*, **30**, 1211–1231, https://doi.org/10.1175/JCLI-D-16-0371.1.

Di Girolamo, L., G. Zhao, G. Zhang, Z. Wang, J. Loveridge, and A. Mitra, 2025: Decadal changes in atmospheric circulation detected in cloud motion vectors. *Nature*, **643**, 983–987, https://doi.org/10.1038/s41586-025-09242-1.

Dix, M., and Coauthors, 2019a: CSIRO-ARCCSS ACCESS-CM2 model output prepared for CMIP6 ScenarioMIP ssp585. Earth System Grid Federation, accessed 2 November 2026, https://doi.org/10.22033/ESGF/CMIP6.4332.

——, and Coauthors, 2019b: CSIRO-ARCCSS ACCESS-CM2 model output prepared for CMIP6 CMIP historical. Earth System Grid Federation, accessed 2 November 2026, https://doi.org/10.22033/ESGF/CMIP6.4271.

Donat, M. G., A. J. Pitman, and O. Angélil, 2018: Understanding and reducing future uncertainty in midlatitude daily heat extremes via land surface feedback constraints. *Geophysical Research Letters*, **45**, 10627–10636, https://doi.org/10.1029/2018GL079128.

Dutheil, C., and Coauthors, 2020: Impact of projected sea surface temperature biases on tropical cyclones projections in the South Pacific. *Scientific Reports*, **10**, 4838, https://doi.org/10.1038/s41598-020-61570-6.

EC-Earth Consortium (EC-Earth), 2018: EC-Earth-Consortium EC-Earth3P-HR model output prepared for CMIP6 HighResMIP. Earth System Grid Federation, accessed 2 November 2026, https://doi.org/10.22033/ESGF/CMIP6.2323.

——, 2019a: EC-Earth-Consortium EC-Earth3 model output prepared for CMIP6 ScenarioMIP ssp585. Earth System Grid Federation, accessed 2 November 2026, https://doi.org/10.22033/ESGF/CMIP6.4912.

——, 2019b: EC-Earth-Consortium EC-Earth3P model output prepared for CMIP6 HighResMIP. Earth System Grid Federation, accessed 2 November 2026, https://doi.org/10.22033/ESGF/CMIP6.2322.

——, 2019c: EC-Earth-Consortium EC-Earth3 model output prepared for CMIP6 CMIP historical. Earth System Grid Federation, accessed 2 November 2026, https://doi.org/10.22033/ESGF/CMIP6.4700.

Emanuel, K. A., 2013: Downscaling CMIP5 climate models shows increased tropical cyclone activity over the 21st century. *Proceedings of the National Academy of Sciences*, **110**, 12219–12224, https://doi.org/10.1073/pnas.1301293110.

——, and D. S. Nolan, 2004: Tropical cyclone activity and the global climate system. 26th Conference on Hurricanes and Tropical Meteorology, Miami, FL, American Meteorological Society, 10A.2.

Eyring, V., S. Bony, G. A. Meehl, C. A. Senior, B. Stevens, R. J. Stouffer, and K. E. Taylor, 2016: Overview of the Coupled Model Intercomparison Project Phase 6 (CMIP6) experimental design and organization. *Geoscientific Model Development*, **9**, 1937–1958, https://doi.org/10.5194/gmd-9-1937-2016.

Feng, X., N. P. Klingaman, and K. I. Hodges, 2021: Poleward migration of western North Pacific tropical cyclones related to changes in cyclone seasonality. *Nature Communications*, **12**, 6210, https://doi.org/10.1038/s41467-021-26369-7.

Fu, D., X. Liu, F. S. Castruccio, G. Zhang, P. Chang, and G. Danabasoglu, 2026: Global warming amplifies inland compound risks from tropical cyclones. *Nature Climate Change*, in press.

Gahtan, J., K. R. Knapp, C. J. Schreck, H. J. Diamond, J. P. Kossin, and M. C. Kruk, 2024: International Best Track Archive for Climate Stewardship (IBTrACS) project, version 4r01. NOAA National Centers for Environmental Information, https://doi.org/10.25921/82TY-9E16.

Gao, C., and N. Lin, 2026: A common warming-dependent decline emerges from divergent projections of tropical cyclone frequency. *arXiv*, 2609.16521, https://doi.org/10.48550/arXiv.2609.16521.

Gelaro, R., and Coauthors, 2017: The Modern-Era Retrospective Analysis for Research and Applications, version 2 (MERRA-2). *Journal of Climate*, **30**, 5419–5454, https://doi.org/10.1175/JCLI-D-16-0758.1.

Good, P., 2020: MOHC HadGEM3-GC31-LL model output prepared for CMIP6 ScenarioMIP ssp585. Earth System Grid Federation, accessed 2 November 2026, https://doi.org/10.22033/ESGF/CMIP6.10901.

Gray, W. M., 1968: Global view of the origin of tropical disturbances and storms. *Monthly Weather Review*, **96**, 669–700, https://doi.org/10.1175/1520-0493(1968)096<0669:GVOTOO>2.0.CO;2.

Grise, K. M., and Coauthors, 2019: Recent tropical expansion: Natural variability or forced response? *Journal of Climate*, **32**, 1551–1571, https://doi.org/10.1175/JCLI-D-18-0444.1.

Gutjahr, O., D. Putrasahan, K. Lohmann, J. H. Jungclaus, J.-S. von Storch, N. Brüggemann, H. Haak, and A. Stössel, 2019: Max Planck Institute Earth System Model (MPI-ESM1.2) for the High-Resolution Model Intercomparison Project (HighResMIP). *Geoscientific Model Development*, **12**, 3241–3281, https://doi.org/10.5194/gmd-12-3241-2019.

Haarsma, R. J., and Coauthors, 2016: High Resolution Model Intercomparison Project (HighResMIP v1.0) for CMIP6. *Geoscientific Model Development*, **9**, 4185–4208, https://doi.org/10.5194/gmd-9-4185-2016.

Hall, A., and X. Qu, 2006: Using the current seasonal cycle to constrain snow albedo feedback in future climate change. *Geophysical Research Letters*, **33**, L03502, https://doi.org/10.1029/2005GL025127.

——, P. Cox, C. Huntingford, and S. Klein, 2019: Progressing emergent constraints on future climate change. *Nature Climate Change*, **9**, 269–278, https://doi.org/10.1038/s41558-019-0436-6.

Hausfather, Z., and G. P. Peters, 2020: Emissions – the ‘business as usual’ story is misleading. *Nature*, **577**, 618–620, https://doi.org/10.1038/d41586-020-00177-3.

Hersbach, H., and Coauthors, 2020: The ERA5 global reanalysis. *Quarterly Journal of the Royal Meteorological Society*, **146**, 1999–2049, https://doi.org/10.1002/qj.3803.

Hilgenbrink, C. C., and D. L. Hartmann, 2018: The response of Hadley circulation extent to an idealized representation of poleward ocean heat transport in an aquaplanet GCM. *Journal of Climate*, **31**, 9753–9770, https://doi.org/10.1175/JCLI-D-18-0324.1.

Hodges, K., A. Cobb, and P. L. Vidale, 2017: How well are tropical cyclones represented in reanalysis datasets? *Journal of Climate*, **30**, 5243–5264, https://doi.org/10.1175/JCLI-D-16-0557.1.

Horn, M., and Coauthors, 2014: Tracking scheme dependence of simulated tropical cyclone response to idealized climate simulations. *Journal of Climate*, **27**, 9197–9213, https://doi.org/10.1175/JCLI-D-14-00200.1.

Hoskins, B. J., G.-Y. Yang, and R. M. Fonseca, 2020: The detailed dynamics of the June–August Hadley Cell. *Quarterly Journal of the Royal Meteorological Society*, **146**, 557–575, https://doi.org/10.1002/qj.3702.

Hsieh, T.-L., G. A. Vecchi, W. Yang, I. M. Held, and S. T. Garner, 2020: Large-scale control on the frequency of tropical cyclones and seeds: A consistent relationship across a hierarchy of global atmospheric models. *Climate Dynamics*, **55**, 3177–3196, https://doi.org/10.1007/s00382-020-05446-5.

Hsu, W.-C., C. M. Patricola, and P. Chang, 2019: The impact of climate model sea surface temperature biases on tropical cyclone simulations. Climate Dynamics, 53, 173–192, https://doi.org/10.1007/s00382-018-4577-5.

IPCC, 2023: *Climate Change 2023: Synthesis Report*. IPCC, https://doi.org/10.59327/IPCC/AR6-9789291691647.

Jackson, L., 2020: MOHC HadGEM3-GC31-MM model output prepared for CMIP6 ScenarioMIP ssp585. Earth System Grid Federation, accessed 2 November 2026, https://doi.org/10.22033/ESGF/CMIP6.10902.

Jones, K. R., J.-Y. Zhuo, S. J. Camargo, K. I. Hodges, S. S. Bell, and S. S. Chand, 2026: Re-examining historical trends of tropical cyclone frequency. *Geophysical Research Letters*, **53**, e2026GL122083, https://doi.org/10.1029/2026GL122083.

Jungclaus, J., and Coauthors, 2019: MPI-M MPI-ESM1.2-HR model output prepared for CMIP6 CMIP historical. Earth System Grid Federation, accessed 2 November 2026, https://doi.org/10.22033/ESGF/CMIP6.6594.

Kang, S. M., 2020: Extratropical influence on the tropical rainfall distribution. *Current Climate Change Reports*, **6**, 24–36, https://doi.org/10.1007/s40641-020-00154-y.

——, and J. Lu, 2012: Expansion of the Hadley cell under global warming: Winter versus summer. *Journal of Climate*, **25**, 8387–8393, https://doi.org/10.1175/JCLI-D-12-00323.1.

——, I. M. Held, D. M. W. Frierson, and M. Zhao, 2008: The response of the ITCZ to extratropical thermal forcing: Idealized slab-ocean experiments with a GCM. *Journal of Climate*, **21**, 3521–3532, https://doi.org/10.1175/2007JCLI2146.1.

Kim, Y., Y. Noh, D. Kim, M.-I. Lee, H. J. Lee, S. Y. Kim, and D. Kim, 2019a: KIOST KIOST-ESM model output prepared for CMIP6 ScenarioMIP ssp585. Earth System Grid Federation, accessed 2 November 2026, https://doi.org/10.22033/ESGF/CMIP6.11249.

——, ——, ——, ——, ——, ——, and ——, 2019b: KIOST KIOST-ESM model output prepared for CMIP6 CMIP historical. Earth System Grid Federation, accessed 2 November 2026, https://doi.org/10.22033/ESGF/CMIP6.5296.

Klein, S. A., and A. Hall, 2015: Emergent constraints for cloud feedbacks. *Current Climate Change Reports*, **1**, 276–287, https://doi.org/10.1007/s40641-015-0027-1.

Knapp, K. R., M. C. Kruk, D. H. Levinson, H. J. Diamond, and C. J. Neumann, 2010: The International Best Track Archive for Climate Stewardship (IBTrACS). *Bulletin of the American Meteorological Society*, **91**, 363–376, https://doi.org/10.1175/2009BAMS2755.1.

Knutson, T., and Coauthors, 2010: Tropical cyclones and climate change. *Nature Geoscience*, **3**, 157–163, https://doi.org/10.1038/ngeo779.

——, and Coauthors, 2019: Tropical cyclones and climate change assessment: Part I: Detection and attribution. *Bulletin of the American Meteorological Society*, **100**, 1987–2007, https://doi.org/10.1175/BAMS-D-18-0189.1.

——, and Coauthors, 2020: Tropical cyclones and climate change assessment: Part II: Projected response to anthropogenic warming. *Bulletin of the American Meteorological Society*, **101**, E303–E322, https://doi.org/10.1175/BAMS-D-18-0194.1.

Knutti, R., D. Masson, and A. Gettelman, 2013: Climate model genealogy: Generation CMIP5 and how we got there. *Geophysical Research Letters*, **40**, 1194–1199, https://doi.org/10.1002/grl.50256.

Kosaka, Y., and Coauthors, 2024: The JRA-3Q reanalysis. *Journal of the Meteorological Society of Japan*, **102**, 49–109, https://doi.org/10.2151/jmsj.2024-004.

Kossin, J. P., K. A. Emanuel, and G. A. Vecchi, 2014: The poleward migration of the location of tropical cyclone maximum intensity. *Nature*, **509**, 349–352, https://doi.org/10.1038/nature13278.

Kuma, P., F. A.-M. Bender, and A. R. Jönsson, 2023: Climate model code genealogy and its relation to climate feedbacks and sensitivity. *Journal of Advances in Modeling Earth Systems*, **15**, e2022MS003588, https://doi.org/10.1029/2022MS003588.

Latif, M., N. Keenlyside, and J. Bader, 2007: Tropical sea surface temperature, vertical wind shear, and hurricane development. *Geophysical Research Letters*, **34**, L01710, https://doi.org/10.1029/2006GL027969.

Lee, W.-L., and H.-C. Liang, 2020a: AS-RCEC TaiESM1.0 model output prepared for CMIP6 ScenarioMIP ssp585. Earth System Grid Federation, accessed 2 November 2026, https://doi.org/10.22033/ESGF/CMIP6.9823.

——, and ——, 2020b: AS-RCEC TaiESM1.0 model output prepared for CMIP6 CMIP historical. Earth System Grid Federation, accessed 2 November 2026, https://doi.org/10.22033/ESGF/CMIP6.9755.

Li, G., and S.-P. Xie, 2012: Origins of tropical-wide SST biases in CMIP multi-model ensembles. Geophysical Research Letters, 39, L22703, https://doi.org/10.1029/2012GL053777.

Lin, J., C.-Y. Lee, S. J. Camargo, and A. Sobel, 2024: Poleward migration of the latitude of maximum tropical cyclone intensity—forced or natural? *Journal of Climate*, **37**, 5453–5463, https://doi.org/10.1175/JCLI-D-23-0705.1.

Lovato, T., and D. Peano, 2020a: CMCC CMCC-CM2-SR5 model output prepared for CMIP6 ScenarioMIP ssp585. Earth System Grid Federation, accessed 2 November 2026, https://doi.org/10.22033/ESGF/CMIP6.3896.

——, and ——, 2020b: CMCC CMCC-CM2-SR5 model output prepared for CMIP6 CMIP historical. Earth System Grid Federation, accessed 2 November 2026, https://doi.org/10.22033/ESGF/CMIP6.3825.

——, ——, and M. Butenschön, 2021a: CMCC CMCC-ESM2 model output prepared for CMIP6 ScenarioMIP ssp585. Earth System Grid Federation, accessed 2 November 2026, https://doi.org/10.22033/ESGF/CMIP6.13259.

——, ——, and ——, 2021b: CMCC CMCC-ESM2 model output prepared for CMIP6 CMIP historical. Earth System Grid Federation, accessed 2 November 2026, https://doi.org/10.22033/ESGF/CMIP6.13195.

Merlis, T. M., M. Zhao, and I. M. Held, 2013: The sensitivity of hurricane frequency to ITCZ changes and radiatively forced warming in aquaplanet simulations. *Geophysical Research Letters*, **40**, 4109–4114, https://doi.org/10.1002/grl.50680.

Mizuta, R., and Coauthors, 2017: Over 5,000 years of ensemble future climate simulations by 60-km global and 20-km regional atmospheric models. *Bulletin of the American Meteorological Society*, **98**, 1383–1398, https://doi.org/10.1175/BAMS-D-16-0099.1.

NASA Goddard Institute For Space Studies (NASA/GISS), 2018: NASA-GISS GISS-E2.1G model output prepared for CMIP6 CMIP historical. Earth System Grid Federation, accessed 2 November 2026, https://doi.org/10.22033/ESGF/CMIP6.7127.

——, 2020: NASA-GISS GISS-E2.1G model output prepared for CMIP6 ScenarioMIP ssp585. Earth System Grid Federation, accessed 2 November 2026, https://doi.org/10.22033/ESGF/CMIP6.7460.

O’Gorman, P. A., 2012: Sensitivity of tropical precipitation extremes to climate change. *Nature Geoscience*, **5**, 697–700, https://doi.org/10.1038/ngeo1568.

O’Neill, B. C., and Coauthors, 2016: The Scenario Model Intercomparison Project (ScenarioMIP) for CMIP6. *Geoscientific Model Development*, **9**, 3461–3482, https://doi.org/10.5194/gmd-9-3461-2016.

Oort, A. H., and J. J. Yienger, 1996: Observed interannual variability in the Hadley circulation and its connection to ENSO. *Journal of Climate*, **9**, 2751–2767, https://doi.org/10.1175/1520-0442(1996)009<2751:OIVITH>2.0.CO;2.

Paik, S., S.-I. An, S.-K. Min, A. D. King, and S.-K. Kim, 2023: Emergent constraints on future extreme precipitation intensification: From global to continental scales. *Weather and Climate Extremes*, **42**, 100613, https://doi.org/10.1016/j.wace.2023.100613.

Pausata, F. S. R., and S. J. Camargo, 2019: Tropical cyclone activity affected by volcanically induced ITCZ shifts. *Proceedings of the National Academy of Sciences*, **116**, 7732–7737, https://doi.org/10.1073/pnas.1900777116.

Reed, K. A., J. T. Bacmeister, N. A. Rosenbloom, M. F. Wehner, S. C. Bates, P. H. Lauritzen, J. E. Truesdale, and C. Hannay, 2015: Impact of the dynamical core on the direct simulation of tropical cyclones in a high-resolution global model. Geophysical Research Letters, 42, 3603–3608, https://doi.org/10.1002/2015GL063974.

Ridley, J., M. Menary, T. Kuhlbrodt, M. Andrews, and T. Andrews, 2019a: MOHC HadGEM3-GC31-LL model output prepared for CMIP6 CMIP historical. Earth System Grid Federation, accessed 2 November 2026, https://doi.org/10.22033/ESGF/CMIP6.6109.

——, ——, ——, ——, and ——, 2019b: MOHC HadGEM3-GC31-MM model output prepared for CMIP6 CMIP historical. Earth System Grid Federation, accessed 2 November 2026, https://doi.org/10.22033/ESGF/CMIP6.6112.

Roberts, M., 2017: MOHC HadGEM3-GC31-HM model output prepared for CMIP6 HighResMIP. Earth System Grid Federation, accessed 2 November 2026, https://doi.org/10.22033/ESGF/CMIP6.446.

——, 2018: MOHC HadGEM3-GC31-HH model output prepared for CMIP6 HighResMIP. Earth System Grid Federation, accessed 2 November 2026, https://doi.org/10.22033/ESGF/CMIP6.445.

Roberts, M. J., and Coauthors, 2020: Projected future changes in tropical cyclones using the CMIP6 HighResMIP multimodel ensemble. *Geophysical Research Letters*, **47**, e2020GL088662, https://doi.org/10.1029/2020GL088662.

——, and Coauthors, 2025: High-Resolution Model Intercomparison Project phase 2 (HighResMIP2) towards CMIP7. *Geoscientific Model Development*, **18**, 1307–1332, https://doi.org/10.5194/gmd-18-1307-2025.

Sanderson, B. M., R. Knutti, and P. Caldwell, 2015: A representative democracy to reduce interdependency in a multimodel ensemble. *Journal of Climate*, **28**, 5171–5194, https://doi.org/10.1175/JCLI-D-14-00362.1.

——, A. G. Pendergrass, C. D. Koven, F. Brient, B. B. B. Booth, R. A. Fisher, and R. Knutti, 2021: The potential for structural errors in emergent constraints. *Earth System Dynamics*, **12**, 899–918, https://doi.org/10.5194/esd-12-899-2021.

Schlund, M., A. Lauer, P. Gentine, S. C. Sherwood, and V. Eyring, 2020: Emergent constraints on equilibrium climate sensitivity in CMIP5: Do they hold for CMIP6? *Earth System Dynamics*, **11**, 1233–1258, https://doi.org/10.5194/esd-11-1233-2020.

Schneider, T., T. Bischoff, and G. H. Haug, 2014: Migrations and dynamics of the intertropical convergence zone. *Nature*, **513**, 45–53, https://doi.org/10.1038/nature13636.

Schupfner, M., and Coauthors, 2019: DKRZ MPI-ESM1.2-HR model output prepared for CMIP6 ScenarioMIP ssp585. Earth System Grid Federation, accessed 2 November 2026, https://doi.org/10.22033/ESGF/CMIP6.4403.

Seland, Ø., and Coauthors, 2019a: NCC NorESM2-LM model output prepared for CMIP6 ScenarioMIP ssp585. Earth System Grid Federation, accessed 2 November 2026, https://doi.org/10.22033/ESGF/CMIP6.8319.

——, and Coauthors, 2019b: NCC NorESM2-LM model output prepared for CMIP6 CMIP historical. Earth System Grid Federation, accessed 2 November 2026, https://doi.org/10.22033/ESGF/CMIP6.8036.

Sharmila, S., and K. J. E. Walsh, 2018: Recent poleward shift of tropical cyclone formation linked to Hadley cell expansion. *Nature Climate Change*, **8**, 730–736, https://doi.org/10.1038/s41558-018-0227-5.

Shiogama, H., M. Abe, and H. Tatebe, 2019: MIROC MIROC6 model output prepared for CMIP6 ScenarioMIP ssp585. Earth System Grid Federation, accessed 2 November 2026, https://doi.org/10.22033/ESGF/CMIP6.5771.

Shiogama, H., M. Hayashi, N. Hirota, T. Ogura, H. Kim, and M. Watanabe, 2025: Combined emergent constraints on future extreme precipitation changes. *Nature Communications*, **16**, 5293, https://doi.org/10.1038/s41467-025-60385-1.

Simpson, I. R., T. A. Shaw, and R. Seager, 2014: A diagnosis of the seasonally and longitudinally varying midlatitude circulation response to global warming. *Journal of the Atmospheric Sciences*, **71**, 2489–2515, https://doi.org/10.1175/JAS-D-13-0325.1.

——, K. A. McKinnon, F. V. Davenport, M. Tingley, F. Lehner, A. Al Fahad, and D. Chen, 2021: Emergent constraints on the large-scale atmospheric circulation and regional hydroclimate: Do they still work in CMIP6 and how much can they actually constrain the future? *Journal of Climate*, **34**, 6355–6377, https://doi.org/10.1175/JCLI-D-21-0055.1.

Simpson, I. R., and Coauthors, 2025: Confronting Earth System Model trends with observations. *Science Advances*, **11**, eadt8035, https://doi.org/10.1126/sciadv.adt8035.

Sippel, S., J. Zscheischler, M. D. Mahecha, R. Orth, M. Reichstein, M. Vogel, and S. I. Seneviratne, 2017: Refining multi-model projections of temperature extremes by evaluation against land–atmosphere coupling diagnostics. *Earth System Dynamics*, **8**, 387–403, https://doi.org/10.5194/esd-8-387-2017.

Sobel, A. H., A. A. Wing, S. J. Camargo, C. M. Patricola-DiRosario, G. A. Vecchi, C.-Y. Lee, and M. K. Tippett, 2021: Tropical cyclone frequency. *Earth’s Future*, **9**, e2021EF002275, https://doi.org/10.1029/2021EF002275.

——, and Coauthors, 2023: Near-term tropical cyclone risk and coupled Earth system model biases. *Proceedings of the National Academy of Sciences*, **120**, e2209631120, https://doi.org/10.1073/pnas.2209631120.

von Storch, J.-S., and Coauthors, 2017: MPI-M MPI-ESM1.2-XR model output prepared for CMIP6 HighResMIP. Earth System Grid Federation, accessed 2 November 2026, https://doi.org/10.22033/ESGF/CMIP6.10290.

Studholme, J., and S. Gulev, 2018: Concurrent changes to Hadley circulation and the meridional distribution of tropical cyclones. *Journal of Climate*, **31**, 4367–4389, https://doi.org/10.1175/JCLI-D-17-0852.1.

——, A. V. Fedorov, S. K. Gulev, K. Emanuel, and K. Hodges, 2022: Poleward expansion of tropical cyclone latitudes in warming climates. *Nature Geoscience*, **15**, 14–28, https://doi.org/10.1038/s41561-021-00859-1.

Tatebe, H., and M. Watanabe, 2018: MIROC MIROC6 model output prepared for CMIP6 CMIP historical. Earth System Grid Federation, accessed 2 November 2026, https://doi.org/10.22033/ESGF/CMIP6.5603.

Thackeray, C. W., A. Hall, J. Norris, and D. Chen, 2022: Constraining the increased frequency of global precipitation extremes under warming. *Nature Climate Change*, **12**, 441–448, https://doi.org/10.1038/s41558-022-01329-1.

Tippett, M. K., S. J. Camargo, and A. H. Sobel, 2011: A Poisson regression index for tropical cyclone genesis and the role of large-scale vorticity in genesis. *Journal of Climate*, **24**, 2335–2357, https://doi.org/10.1175/2010JCLI3811.1.

Tokarska, K. B., M. B. Stolpe, S. Sippel, E. M. Fischer, C. J. Smith, F. Lehner, and R. Knutti, 2020: Past warming trend constrains future warming in CMIP6 models. *Science Advances*, **6**, eaaz9549, https://doi.org/10.1126/sciadv.aaz9549.

Ullrich, P. A., and C. M. Zarzycki, 2017: TempestExtremes: A framework for scale-insensitive pointwise feature tracking on unstructured grids. *Geoscientific Model Development*, **10**, 1069–1090, https://doi.org/10.5194/gmd-10-1069-2017.

——, ——, E. E. McClenny, M. C. Pinheiro, A. M. Stansfield, and K. A. Reed, 2021: TempestExtremes v2.1: A community framework for feature detection, tracking, and analysis in large datasets. *Geoscientific Model Development*, **14**, 5023–5048, https://doi.org/10.5194/gmd-14-5023-2021.

Vecchi, G. A., and B. J. Soden, 2007: Increased tropical Atlantic wind shear in model projections of global warming. *Geophysical Research Letters*, **34**, L08702, https://doi.org/10.1029/2006GL028905.

——, and Coauthors, 2019: Tropical cyclone sensitivities to CO2 doubling: Roles of atmospheric resolution, synoptic variability and background climate changes. *Climate Dynamics*, **53**, 5999–6033, https://doi.org/10.1007/s00382-019-04913-y.

Voldoire, A., 2018: CMIP6 simulations of the CNRM-CERFACS based on CNRM-CM6-1 model for CMIP experiment historical. Earth System Grid Federation, accessed 2 November 2026, https://doi.org/10.22033/ESGF/CMIP6.4066.

——, 2019a: CNRM-CERFACS CNRM-CM6-1-HR model output prepared for CMIP6 ScenarioMIP ssp585. Earth System Grid Federation, accessed 2 November 2026, https://doi.org/10.22033/ESGF/CMIP6.4225.

——, 2019b: CNRM-CERFACS CNRM-CM6-1 model output prepared for CMIP6 ScenarioMIP ssp585. Earth System Grid Federation, accessed 2 November 2026, https://doi.org/10.22033/ESGF/CMIP6.4224.

——, 2019c: CNRM-CERFACS CNRM-CM6-1-HR model output prepared for CMIP6 CMIP historical. Earth System Grid Federation, accessed 2 November 2026, https://doi.org/10.22033/ESGF/CMIP6.4067.

Walker, C. C., and T. Schneider, 2006: Eddy influences on Hadley circulations: Simulations with an idealized GCM. *Journal of the Atmospheric Sciences*, **63**, 3333–3350, https://doi.org/10.1175/JAS3821.1.

Wang, F., L. Zhang, and J. Zhao, 2025: Distinct future changes and biases of tropical cyclone activities between fully-coupled and atmospheric-only models in the CMIP6-HighResMIP. *Journal of Geophysical Research: Atmospheres*, **130**, e2024JD042615, https://doi.org/10.1029/2024JD042615.

Watt-Meyer, O., and D. M. W. Frierson, 2019: ITCZ width controls on Hadley cell extent and eddy-driven jet position and their response to warming. *Journal of Climate*, **32**, 1151–1166, https://doi.org/10.1175/JCLI-D-18-0434.1.

Waugh, D. W., and Coauthors, 2018: Revisiting the relationship among metrics of tropical expansion. *Journal of Climate*, **31**, 7565–7581, https://doi.org/10.1175/JCLI-D-18-0108.1.

Wenzel, S., P. M. Cox, V. Eyring, and P. Friedlingstein, 2016: Projected land photosynthesis constrained by changes in the seasonal cycle of atmospheric CO2. *Nature*, **538**, 499–501, https://doi.org/10.1038/nature19772.

Westfall, P. H., and S. S. Young, 1993: *Resampling-Based Multiple Testing: Examples and Methods for p-Value Adjustment*. Wiley, 340 pp.

Wieners, K.-H., and Coauthors, 2019a: MPI-M MPI-ESM1.2-LR model output prepared for CMIP6 ScenarioMIP ssp585. Earth System Grid Federation, accessed 2 November 2026, https://doi.org/10.22033/ESGF/CMIP6.6705.

——, and Coauthors, 2019b: MPI-M MPI-ESM1.2-LR model output prepared for CMIP6 CMIP historical. Earth System Grid Federation, accessed 2 November 2026, https://doi.org/10.22033/ESGF/CMIP6.6595.

Williamson, M. S., C. W. Thackeray, P. M. Cox, A. Hall, C. Huntingford, and F. J. M. M. Nijsse, 2021: Emergent constraints on climate sensitivities. *Reviews of Modern Physics*, **93**, 025004, https://doi.org/10.1103/RevModPhys.93.025004.

Woollings, T., M. Drouard, C. H. O’Reilly, D. M. H. Sexton, and C. McSweeney, 2023: Trends in the atmospheric jet streams are emerging in observations and could be linked to tropical warming. *Communications Earth & Environment*, **4**, 125, https://doi.org/10.1038/s43247-023-00792-8.

Wu, T., and Coauthors, 2018: BCC BCC-CSM2MR model output prepared for CMIP6 CMIP historical. Earth System Grid Federation, accessed 2 November 2026, https://doi.org/10.22033/ESGF/CMIP6.2948.

Xin, X., and Coauthors, 2019: BCC BCC-CSM2MR model output prepared for CMIP6 ScenarioMIP ssp585. Earth System Grid Federation, accessed 2 November 2026, https://doi.org/10.22033/ESGF/CMIP6.3050.

Yukimoto, S., and Coauthors, 2019a: MRI MRI-ESM2.0 model output prepared for CMIP6 ScenarioMIP ssp585. Earth System Grid Federation, accessed 2 November 2026, https://doi.org/10.22033/ESGF/CMIP6.6929.

——, and Coauthors, 2019b: MRI MRI-ESM2.0 model output prepared for CMIP6 CMIP historical. Earth System Grid Federation, accessed 2 November 2026, https://doi.org/10.22033/ESGF/CMIP6.6842.

Zhang, G., 2023: Warming-induced contraction of tropical convection delays and reduces tropical cyclone formation. *Nature Communications*, **14**, 6274, https://doi.org/10.1038/s41467-023-41911-5.

——, and Z. Wang, 2013: Interannual variability of the Atlantic Hadley circulation in boreal summer and its impacts on tropical cyclone activity. *Journal of Climate*, **26**, 8529–8544, https://doi.org/10.1175/JCLI-D-12-00802.1.

——, ——, T. J. Dunkerton, M. S. Peng, and G. Magnusdottir, 2016: Extratropical impacts on Atlantic tropical cyclone activity. *Journal of the Atmospheric Sciences*, **73**, 1401–1418, https://doi.org/10.1175/JAS-D-15-0154.1.

——, L. G. Silvers, M. Zhao, and T. R. Knutson, 2021: Idealized aquaplanet simulations of tropical cyclone activity: Significance of temperature gradients, Hadley circulation, and zonal asymmetry. *Journal of the Atmospheric Sciences*, **78**, 877–902, https://doi.org/10.1175/JAS-D-20-0079.1.

Zhao, M., and I. M. Held, 2012: TC-permitting GCM simulations of hurricane frequency response to sea surface temperature anomalies projected for the late-twenty-first century. *Journal of Climate*, **25**, 2995–3009, https://doi.org/10.1175/JCLI-D-11-00313.1.

——, and T. Knutson, 2024: Crucial role of sea surface temperature warming patterns in near-term high-impact weather and climate projection. *npj Climate and Atmospheric Science*, **7**, 130, https://doi.org/10.1038/s41612-024-00681-7.

Zheng, Y., B. Sun, J. Tang, J. Huang, R. Xue, W. Li, S. Zhou, and T. Wang, 2026: Upper Hadley circulation intensity response to future global warming scenarios. *Atmospheric and Oceanic Science Letters*, 100861, https://doi.org/10.1016/j.aosl.2026.100861.